\documentclass[11pt]{article}
\usepackage[margin=1in]{geometry}
\usepackage{algorithmicx}

\usepackage{enumitem}

\usepackage[utf8]{inputenc}
\usepackage{authblk}
\usepackage{amsmath, amssymb, amsthm, thmtools, amsfonts, bm, bbm, thm-restate}
\usepackage{algorithm}
\usepackage{algorithmicx}
\usepackage[noend]{algpseudocode}
\usepackage[numbers,sort]{natbib}

\usepackage{asymptote}
\usepackage{graphicx}
\usepackage{todonotes}
\usepackage{multirow}
\usepackage{comment}
\usepackage{dsfont}
\usepackage{bigstrut}
\usepackage{caption}
\usepackage{subcaption}
\usepackage{multirow}
\usepackage{makecell}
\usepackage{booktabs}
\usepackage{xcolor}
\usepackage[referable]{threeparttablex}

\usepackage{commath}

\definecolor{BrickRed}{rgb}{0.8,0.25,0.33}
\usepackage[pagebackref,colorlinks,citecolor=blue,linkcolor=blue]{hyperref}

\usepackage{enumitem}
\usepackage[normalem]{ulem}

\usepackage[framemethod=tikz]{mdframed}
\usepackage{nicefrac}

\usepackage{tikz}
\usetikzlibrary{positioning, fit, calc}

\usepackage{pifont}%

\usepackage{booktabs,array,xcolor,colortbl}
\definecolor{futuregray}{RGB}{235,235,235} 

\newtheorem{thm}{Theorem}[section]

\newtheorem{cor}[thm]{Corollary}

\newtheorem{fact}[thm]{Fact}
\newtheorem{lem}[thm]{Lemma}
\newtheorem{lemma}[thm]{Lemma}

\newtheorem{Def}[thm]{Definition}
\newtheorem{obs}[thm]{Observation}

\newtheorem{rem}[thm]{Remark}
\newtheorem{example}[thm]{Example}

\allowdisplaybreaks

\renewcommand{\Pr}{\mathbb{P}}

\newcommand{\E}{\mathbb{E}}

\newcommand{\eps}{\varepsilon}
\newcommand{\calA}{\mathcal{A}}
\newcommand{\calB}{\mathcal{B}}
\newcommand{\calD}{\mathcal{D}}
\newcommand{\calF}{\mathcal{F}}
\newcommand{\calG}{\mathcal{G}}
\newcommand{\calI}{\mathcal{I}}
\newcommand{\calL}{\mathcal{L}}

\newcommand{\calP}{\mathcal{P}}

\newcommand{\ALG}{\calA\calL\calG}
\newcommand{\PI}{\calP\calI}
\newcommand{\kI}{k\calI}

\renewcommand{\inf}{\operatorname*{inf\vphantom{p}}}

\newcommand{\crroAlg}{0.529}
\newcommand{\crub}{0.473}
\newcommand{\crubratio}{\frac{525}{1109}}
\newcommand{\crlb}{0.439}

\newcommand{\poly}{\mathrm{poly}}

\newcommand{\Ber}{\mathrm{Ber}}
\newcommand{\Uni}{\mathrm{Uni}}
\newenvironment{wrapper}[1]
{
	\vspace{-0.1cm}
	\begin{center}
		\begin{minipage}{\linewidth}
			\begin{mdframed}[hidealllines=true, backgroundcolor=gray!20, leftmargin=0cm,innerleftmargin=0.35cm,innerrightmargin=0.35cm,innertopmargin=0.3cm,innerbottommargin=0.3cm,roundcorner=10pt]
				#1}
			{\end{mdframed}
		\end{minipage}
	\end{center}
	\vspace{-0.1cm}
}

\let\vec\mathbf
\renewcommand{\vec}{\mathbf}



\usepackage{cleveref}

\crefname{thm}{Theorem}{Theorems}
\crefname{cla}{Claim}{Claims}
\crefname{lem}{Lemma}{Lemmas}
\crefname{fact}{Fact}{Facts}
\crefname{Def}{Definition}{Definitions}
\crefname{obs}{Observation}{Observations}
\crefname{cor}{Corollary}{Corollaries}
\crefname{rem}{Remark}{Remarks}

\title{Price of Ignorance in Pairwise-Independent Prophet Inequalities}
\date{\vspace{-1cm}}
\author{Shaza Abdallah}
\author{David Wajc\thanks{This research was supported by the Israel Science Foundation, Grant No.~3200/24 and Taub Family Foundation ``Leader in Science and Technology'' fellowship. Work done in part while the author was visiting UC Berkeley and the University of Waterloo.}}
\affil{Technion --- Israel Institute of Technology}
\date{\vspace{-1.1cm}}

\begin{document}

\maketitle

\begin{abstract}
    Recent work has initiated the study of prophet inequalities under pairwise independence [CGLW WINE’21, GHKL IPCO’24/Math.~Prog.’25, DKP STOC24].
    The best known algorithms for the basic single-item pairwise-independent prophet inequality problem are \emph{correlation blind}: they know the marginal distributions, but are ignorant of the joint distribution. This leads to simple, correlation-robust algorithms, but at what cost?
    
    \medskip 

    Addressing this question, we prove two 
    seemingly contradictory meta-theorems, showing that:~(1) Correlation robustness is ``free'' when comparing with the prophet: correlation-blind algorithms achieve the optimal competitive ratio (of correlation-aware algorithms), but that also (2) Correlation robustness is ``as costly as lack of foresight'' when comparing with the optimal online algorithm: The \emph{price of ignorance} (worst-case blind-to-aware ratio) equals the competitive ratio (worst-case online-to-prophet ratio).
    
    \medskip 
    
    Quantifying the above, we  prove that the price of ignorance (equivalently, the optimal competitive ratio) lies in the range $[\crlb,\crub]$, improving both upper and lower bounds for this problem from $[\sqrt{2}-1, 1/2]\approx [0.414,0.5]$.
    Our upper bound (impossibility result) separates the problem from the fully-independent setting, for which a ratio of $1/2$ is optimal.
    It also separates adversarial arrivals from random-order arrivals (the prophet secretary), for which we give a $\crroAlg$-competitive algorithm.
    Our lower bounds use (blind) single-threshold algorithms, implying robust truthful~mechanisms that are $\crlb$-approximate for online settings with worst-case order and $\crroAlg$-approximate for random-order (and hence also offline and free-order) settings. 
\end{abstract}

\newpage 
{\small
\tableofcontents
}

\newpage
\pagenumbering{arabic}

\section{Introduction   }

In the basic prophet inequality problem, a sequence of values $V_1,\dots,V_n$ drawn from known distributions $V_i\sim \calD_i$ are revealed sequentially.
A gambler must decide at each time $i$ whether to reject the newly-revealed $V_i\geq 0$ and continue to the next value, or stop the game and accrue value $V_i$.
For $t$ the gambler's stopping time, the objective is to maximize the \emph{competitive ratio}, i.e., the ratio of the gambler's value to the hindsight optimal solution, achieved by a clairvoyant \emph{prophet}: 
$$\min_{\calD} \frac{\E_{\vec{V}\sim\calD} [\;\,\E_t [V_t]\;\,]}{\E_{\vec{V}\sim\calD}[\max_i V_i]}.$$

Assuming full independence, i.e., a joint product distribution $\calD=\prod_i \calD_i$, the optimal competitive ratio is $1/2$ \cite{krengel1978semiamarts}, even for multi-dimensional generalizations under matroid constraints and more \cite{kleinberg2012matroid,feldman2015combinatorial,dutting2020prophet,ezra2020online}. 
However, mutual independence is a strong assumption: it is difficult to verify, and rules out dependencies that may occur in practice.
Pairwise independence is a natural relaxation: every pair of values remains independent, while allowing higher-order correlations, giving a richer
model \cite{caragiannis2021relaxing,dughmi2024limitations,gupta2025pairwise}.

This richness, unfortunately, results in a provably harder problem. For matroid prophet inequalities, no constant-competitive ratio is possible \cite{dughmi2024limitations}. In contrast, for the single-item problem, it is open whether a competitive ratio of $1/2$ is achievable, though some algorithms have been ruled out, and the best known algorithms have ratio $\sqrt{2}-1\approx 0.414$ \cite{caragiannis2021relaxing,gupta2025pairwise}.

Notably, known algorithms for the basic problem can be modified to be  \emph{correlation blind}, i.e., ignorant of the joint distribution, needing only the marginal distributions $\calD_1,\dots,\calD_n$ \cite{caragiannis2021relaxing,gupta2025pairwise}.\footnote{Making them blind follows   standard ideas from online contention resolution schemes \cite{feldman2016online}. See \Cref{sec:OCRS}.} 
These are a special case of \emph{distributionally-robust} algorithms, whose guarantees hold on any joint distribution from some ``ambiguity'' set, e.g., pairwise-independent distributions with the given marginals \cite{caragiannis2021relaxing,dughmi2024limitations,gupta2025pairwise,gravin2024robustness}; such algorithms have been studied since the 1950s \cite{scarf1958min}. These tend to be simple, as they need not learn or use the full joint distribution, both of which can be prohibitive.
Do such robustness and simplicity come at a cost?

Summarizing, two questions for pairwise-independent prophet inequalities arise:  (How much) do pairwise-independent correlations reduce the best online-to-prophet guarantee? And how much can an algorithm that knows only the marginals lose relative to one that knows the joint distribution?

\subsection{Our Contributions}

We characterize the cost of correlation blindness (or more positively, correlation robustness), when measured both via the offline and online benchmarks.

Our first result is a proof that \underline{correlation robustness is free}: correlation-blind algorithms are no worse than correlation-aware algorithms when compared with the prophet, including under random-order (``secretary'') arrivals.

\begin{wrapper}
\begin{thm}[Informal; see \Cref{thm:blind-aware-prophet}] \label{thm:prophet-intro}
    The competitive ratios of correlation-blind and correlation-aware prophet (secretary) algorithms under pairwise independence are equal.
\end{thm}
\end{wrapper}

Next, we initiate the study of correlation-blind algorithms' loss when compared against the optimal correlation-aware online algorithm, which we term \emph{price of ignorance (PoI)}.
This is the worst-case ratio over joint (pairwise independent) distributions $\calD$, of the value obtained by a correlation-blind online algorithm knowing only the marginals $\calD_1,\dots,\calD_n$, and the value obtained by a correlation-aware online algorithm knowing the entire joint distribution $\calD$.
(See \Cref{def:poi}.)

This PoI, or worst-case blind-to-aware ratio, is trivially lower bounded by the worst-case blind-to-offline ratio, which by \Cref{thm:blind-aware-prophet} equals the online-to-offline ratio (i.e., the competitive ratio).
Therefore, the PoI is  lower bounded by the  competitive ratio.
Our main result is a proof that this inequality is, in fact, an equality.

\begin{wrapper}
\begin{thm}[Special case of Theorems \ref{thm:meta-poi} \& \ref{thm:meta-ro-poi}, with \Cref{thm:blind-aware-prophet}]\label{thm:result-poi}
    For the pairwise-independent prophet (secretary)  problem, the price of ignorance equals the competitive ratio.
\end{thm}
\end{wrapper}

The above holds for any online optimization problem satisfying mild conditions  (see \Cref{sec:generalPoI}).
Thus, in quite broad settings, \underline{correlation robustness is costly}: from the point of view of correlation-blind algorithms, pairwise independence makes the optimal correlation-aware online algorithm no easier to approximate than the prophetic optimal offline algorithm. 

\Cref{thm:result-poi} combined with known competitive ratio upper bounds for well-studied stochastic optimization yields corresponding PoI upper bounds.
For example, for matroid prophet inequalities, this gives $o(1)$ PoI \cite{dughmi2024limitations}.
For basic prophet inequalities, known upper bounds under full independence (a special case of pairwise independence) yield a PoI upper bound of $1/2$~\cite{krengel1978semiamarts}.
Strengthening this, we show in \Cref{thm:k-wise-opton-tighter} that an upper bound of $1/2+o(1)$ holds even under $k$-wise independence with $k = n-\omega(1)$, i.e., ``almost'' full independence.

The above ratio of $1/2$ turns out to be suboptimal:
for pairwise-independent prophet inequalities, we improve the prior state-of-the-art upper and lower bounds of $[\sqrt{2}-1\approx 0.414,1/2]$  on the competitive ratio (and hence the PoI) \cite{caragiannis2021relaxing,gupta2025pairwise}: 

\begin{wrapper}
\begin{thm}[See Theorems \ref{thm:improved-threshold-algo} \& \ref{thm:competitive-ratio-gap}]\label{thm:comp-ratio-poi}
    The optimal competitive ratio (equivalently, the PoI) for pairwise-independent prophet inequalities lies in the range $[\crlb,\; \crubratio] \approx [\crlb,\; \crub]$. The lower bound is achieved by a single-(randomized-)threshold algorithm with tie-breaking.\footnote{Tie-breaking is necessary: without it single-threshold algorithms are at best $0.4$-competitive \cite{caragiannis2021relaxing}.}
\end{thm}
\end{wrapper}

The $\crub$ upper bound separates pairwise-independent prophet inequalities from independent ones, for which a ratio of $1/2$ is possible \cite{krengel1978semiamarts}. 
Under random-order arrivals (the \emph{prophet secretary problem}), we achieve better bounds of $\crroAlg$.  Combined, these bounds separate the adversarial- from random-order arrival models.
Our adversarial-arrival algorithm works under 
unknown order \cite{chen2026order}, and even
against the almighty-adversary, which chooses the arrival order after the values are realized \cite{feldman2016online}. 
By standard connections, our threshold-based algorithms imply robust truthful posted-price mechanisms under online and offline settings (see \Cref{app:mechanism}).  

Finally, in \Cref{sec:assuming-independence} we show that under pairwise independence, many prophet inequality algorithms designed assuming full independence provide suboptimal approximation of the optimal online algorithm, but are nonetheless constant-competitive. 

\subsection{Further Related Work}

The ``gambler'' terminology in prophet inequalities goes back to the study of martingales in terms of a gambler's ruin in the probability and statistics communities.
Such problems have since seen a revival in the Economics and Computation community due to their connections to mechanism~design \cite{hajiaghayi2007automated,chawla2010multi,kleinberg2012matroid}. See \cite{chow1971great,hill1992survey,lucier2017economic,correa2019prophet,correa2025prophet} for surveys.

The search for simple algorithms that approximate the best algorithm is a common theme in the Economics and Computation literature, e.g., in incentive-compatible settings \cite{hartline2009simple,dutting2019simple}. From a purely stochastic online optimization perspective, a burgeoning line of work similarly studies the approximability of the optimal online algorithm in prophet inequality dynamics using simple online algorithms. These include algorithms that are ``computationally simple'' (fast) \cite{anari2019nearly,papadimitriou2021online,braverman2022max,dutting2023prophet,braun2024approximating,dehaan2024matroid,naor2025online,braverman2025new,sun2026combinatorial,oliveira2027philosopher}, pricing-based \cite{niazadeh2018prophet}, 
inflexible \cite{arnosti2023tight,perez2025iid}, identity-blind \cite{ezra2024choosing}, order-unaware 
\cite{chen2026order}, 
identity-truthful \cite{ezra2026identity}, 
etc. 
These works share a common goal of quantifying the loss in performance incurred by restricting the algorithm’s capabilities---the price of simplicity or robustness.

Two more lines of work on simple algorithms assume less knowledge concerning the marginal distributions $\calD_1,\dots,\calD_n$, but under a joint product distribution $\calD=\prod_{i=1}^n \calD_i$.
The first are sample-based algorithms, which only have access to a few samples (perhaps even a single sample) from each $\calD_i$ \cite{azar2014prophet,correa2019prophet,rubinstein2020optimal,caramanis2022single,cristi2024prophet,dutting2024online,fu2024sample,correa2024sample,ezra2026prophet,abdi2026strong}.
The second is the recent work of \cite{correa2026informativeness}, who assume only knowledge of individual marginal distributions' \emph{moments}, $\E_{V_i \sim \calD_i}[V_i^k]$ (for all $i$ and $k$).
In contrast to the above, we mostly assume full knowledge of the marginal distributions $\calD_i$, but ignorance of the joint correlations.

More broadly, our work relates to distributionally-robust optimization and mechanism design \cite{scarf1958min,carroll2017robustness,bei2019correlation,babaioff2020escaping,kocyigit2020distributionally}, which typically optimize worst-case performance over an ambiguity set. Some works instead compare against a distribution-aware optimum, including online algorithms with unknown independent priors \cite{babaioff2017posting,diakonikolas2021learning,hartline2026prior} and auctions with only marginal moment information, allowing arbitrary correlations \cite{azar2013parametric,giannakopoulos2023robust}.
Closest to our uncertainty model, beyond \cite{caragiannis2021relaxing,gupta2025pairwise}, is Gravin and Wang~\cite{gravin2024robustness}, who study the robustness of fixed auctions to $k$-wise independence, similar to \Cref{sec:assuming-independence}. (See also \Cref{rem:forGWFOCS24}.) However, their benchmark is the same auction under mutual independence, whereas our PoI compares the best correlation-blind online algorithm against the distribution-aware online optimum.

\section{Preliminaries}\label{sec:prelims}

We recall the definition of $k$-wise independence; pairwise  independence is the special case of $k=2$.

\begin{Def}\label{def:k-wise-independence}
    A random vector $\vec{X}=(X_1,\dots,X_n)$ is \emph{$k$-wise independent}, or put otherwise $X_1,\dots,X_n$ are \emph{$k$-wise independent}, if for all $S\subseteq [n]$ of size $|S|\leq k$ and for all sets $A_i$ for $i\in S$:
    $$\Pr\left[\bigwedge_{i\in S}(X_i\in A_i)\right] = \prod_{i\in S}\Pr\left[X_i\in A_i\right].$$
\end{Def}

\paragraph{Notation.} We denote the $i^{th}$ value, drawn from marginal distribution~$\calD_i$, by $V_i\sim \calD_i$. We denote joint distributions with marginals $\calD_1,\dots,\calD_n$ by $\calD$, and denote probability and expectations over $\calD$ by  $\Pr_\calD$ and $\E_\calD$, respectively. We omit the subscript if $\calD$ is clear from context. For the product distribution, $\calD=\prod_i \calD_i$ we use the subscript $\bot$, as in $\Pr_{\bot}$ and $\E_{\bot}$.
Most often $\calD$ will belong to $\PI$ or $\kI$, the sets of pairwise- or $k$-wise-independent distributions. We denote by $\ALG$ the family of online algorithms.
Finally, for algorithm $\calA$ and values $\vec{V}=(V_1,\dots,V_n)$, we let $val(\calA,\vec{V})$ denote the expected value (over $\calA$'s randomness) obtained by $\calA$ on the vector of values $\vec{V}$. 

\medskip 

Our main conceptual contribution is the introduction of the notion of price of ignorance (PoI)---the worst-case ratio over all marginals and pairwise-independent joint distributions, of the best correlation-blind to correlation-aware algorithm's values:

\begin{Def}\label{def:poi}
   The pairwise-independent \emph{Price of Ignorance (PoI)} is 
    $$\inf_{\calD_1,\dots,\calD_n} \sup_{\calB\in \ALG} \inf_{\calD\in \calP\calI} 
\inf_{\calA\in \ALG}
\frac{\E_{\calD}[val(\calB,\vec{V})]}{\E_{\calD}[val(\calA,\vec{V})]}.$$
\end{Def}

The definition extends naturally beyond pairwise independence, to any ambiguity set. It can similarly be defined for any stochastic online optimization problem (see \Cref{sec:correlation-blindness-cost}).

\paragraph{$k$-wise Independence.}
The following standard facts are proven in \Cref{app:prelims} for completeness:
\vspace{-0.5cm}
\begin{restatable}{fact}{closure} \label{fact:closure-props}
If random real vectors $\vec{X}$ and $\vec{Y}$ are both $k$-wise independent, then:
\begin{enumerate}
    \item \label{prop:k->k-1} $\vec{X}$ is $(k-1)$-wise independent.
    \item \label{prop:k-times-constants} $(f_1(X_1),\dots,f_n(X_n))$ is $k$-wise independent for any deterministic functions $f_i:\mathbb{R}\to \mathbb{R}$.
    \item \label{prop:k-products} $X_1,\dots,X_{|\vec{X}|},Y_1,\dots,Y_{|\vec{Y}|}$ are $k$-wise independent if $\vec{X}$ and $\vec{Y}$ are independent of each other.
\end{enumerate}
\end{restatable} 
\begin{restatable}{fact}{convex}\label{fact:mixture}
    Let $\calD^{(1)},\dots,\calD^{(m)}$ be $k$-wise independent distributions with the same marginals. Fix a convex combination of these distributions, $\calD=\sum_i \lambda_i \calD^{(i)}$, obtained by sampling some $\calD^{(i)}$ with probability $\lambda_i\geq 0$ ($\sum_i \lambda_i=1$) and then drawing from $\calD^{(i)}$. Then $\calD$ is itself $k$-wise independent.
\end{restatable}

\paragraph{Some useful distributions.}
We describe a few $k$-wise-independent  distributions and their properties. These are standard, and their proofs are deferred to \Cref{app:prelims}. 

\begin{restatable}{lem}{Tsubsets}\label{lem:unfirom-T-subsets}
    Consider a distribution that samples some discrete $T\in \{0,1,\dots,n\}$ and then samples a uniformly random $T$-set $S\subseteq [n]$, setting $X_i=1$ if and only if $i\in S$. Then $\Pr[X_i=1]=\E[T]/n$ and this distribution is pairwise independent iff $\E\big[{T\choose 2}/{n \choose 2}\big]=(\E[T]/n)^2$.
\end{restatable}

\noindent Other $k$-wise independent distributions we consider are defined in terms of parity of binary strings (using $\oplus$ to denote addition modulo $2$), or more generally modular arithmetic, as in the following.

\begin{restatable}{lem}{kwisedistribution}\label{lem:k-wise-distribution}
Fix an integer $k \ge 1$, an integer $m \ge 2$, and a distribution $\mu$ on
$\mathbb{Z}_m$. Let $n = k+2$. Define random variables
$X_1,\dots,X_n \in \mathbb{Z}_m$ as follows. First sample
$X_n \sim \mu$ and independently 
\[
X_1,\dots,X_{n-2} \overset{\mathrm{iid}}{\sim} \Uni(\mathbb{Z}_m),
\]
and set
\[
X_{n-1}
=
X_n - \sum_{i=1}^{n-2} X_i
\pmod m.
\]
Then $X_1,\dots,X_n$ are $k$-wise independent, $X_n \sim \mu$, and
$X_n$ is determined by $X_1,\dots,X_{n-1}$.
\end{restatable}

A related distribution is the classic minimal example of pairwise-independent distributions that are not fully independent, due to \cite[pg. 47]{bernstein1946theory}: $X_1,X_2\sim \Ber(1/2)$ i.i.d., while $X_3=X_1\oplus X_2$.

\paragraph{Total variation distance.}   Finally, we need the following standard facts (see \Cref{app:prelims}) about total variation distance between discrete probability measures $\calD$ and $\widehat{\calD}$ over common space $\Omega$, 
    $$d_{TV}(\calD,\widehat{\calD}) \triangleq \frac12 \sum_{\omega\in \Omega} \left|\calD(\omega) - \widehat{\calD}(\omega)\right|.$$
    
    \begin{restatable}{lem}{TVbdd}\label{lem:TVbdedvalues}
    For any bounded function $f:\Omega\to \mathbb{R}$, and distributions $\calD$ and $\widehat{\calD}$ on $\Omega$, we have
    \begin{align*}
    \left|\mathbb{E}_{X\sim \calD}[f(X)]-\mathbb{E}_{Y\sim \widehat{\calD}}[f(Y)]\right| & 
    \leq
    2\|f\|_\infty d_{\mathrm{TV}}(\calD,\widehat{\calD}).
    \end{align*}
    \end{restatable}

\begin{restatable}{lem}{TVempirical}(See e.g., \cite{canonne2020short})\label{lem:TV-empirical}
    Let $\calD$ be a distribution over $[n]$ of support size $s$, and let $\widehat{\calD}$ be the empirical distribution of $C$ i.i.d.~samples ${Y}_1,\dots,{Y}_C\overset{iid}{\sim} \calD$, i.e., $\widehat{\calD}(x) = \frac{1}{C}\sum_{i=1}^C \mathds{1}[Y_i = x]$. Then,
        $$\E_{Y_1,\dots,Y_C\overset{\mathrm{iid}}{\sim} \calD} \left[d_{TV}(\calD,\widehat{\calD})\right] \leq \frac{1}{2}\sqrt{\frac{s}{C}}.$$
\end{restatable}
\section{The Cost of Correlation Blindness}\label{sec:correlation-blindness-cost}

In this section we prove our main results concerning the costs of correlation blindness, when comparing with the prophet (\Cref{sec:prophet-equivalence}) and with the optimal online algorithm (\Cref{sec:online-divergence}).

\subsection{The Prophet Benchmark: Equivalence}\label{sec:prophet-equivalence}

In this section we prove that (in one sense) correlation blindness incurs no cost: the same competitive ratio is achievable with and without knowledge of the joint correlations.

\begin{thm}\label{thm:blind-aware-prophet}
For any $k \geq 2$, the optimal competitive ratio of correlation-blind
prophet (secretary) algorithms under $k$-wise independence is equal to that of correlation-aware
algorithms.
\end{thm}

Recall that the competitive ratio of correlation-blind algorithms is 
$$\inf_{\calD_1,\dots,\calD_n} \sup_{\calA\in \ALG} \inf_{\calD\in \kI} \frac{\E_{\vec{V}\sim \calD}[val(\calA,\vec{V})]}{\E_{\vec{V}\sim \calD}[\max_i V_i]},$$
while for correlation-aware algorithms the optimal competitive ratio is 
$$\inf_{\calD_1,\dots,\calD_n}  \inf_{\calD\in \kI}  \sup_{\calA\in \ALG}\frac{\E_{\vec{V}\sim \calD}[val(\calA,\vec{V})]}{\E_{\vec{V}\sim \calD}[\max_i V_i]}.$$
We define the competitive ratios \emph{given} marginals $\calD_1,\dots,\calD_n$ to be the above, with  $\inf_{\calD_1,\dots,\calD_n}$ dropped.
For such fixed marginals $\calD_1,\dots,\calD_n$, the inverted order between $\sup_\calA$ and $\inf_{\calD\in \kI}$ in both ratios suggests an application of a minimax theorem to prove \Cref{thm:blind-aware-prophet}, such as von Neumann's finite matrix minimax theorem.

\begin{lem}[\cite{von1959theory}]\label{lem:minimax}
Let
$ X = \left\{\vec{x} \in [0,1]^s : \sum_{i=1}^{s} x_i = 1\right\}, Y = \left\{\vec{y} \in [0,1]^m : \sum_{j=1}^{m} y_j = 1\right\},
$
and let $f(\vec{x},\vec{y})=\vec{x}^{\top}A\vec{y}$ be bilinear, for some matrix
$A\in\mathbb{R}^{s\times m}$. Then,
\[
\max_{\vec{x}\in X}\min_{\vec{y}\in Y} x^{\top}Ay
=
\min_{\vec{y}\in Y}\max_{\vec{x}\in X} x^{\top}Ay.
\]
\end{lem}

Following Yao's Lemma (an application of \Cref{lem:minimax}), for fixed marginals $\calD_1,\dots,\calD_n$, we want to take $X$ to be all randomized algorithms (i.e., distributions over deterministic algorithms), $Y$ to be all $k$-wise-independent joint distributions with these marginals, and $f(\vec{x},\vec{y})$ to be the resulting competitive ratio: $f(\vec{x},\vec{y})=\E_{\calA\sim \vec{x}, \calD\sim \vec{y}}\frac{\E_{\vec{V}\sim \calD} [val(\calA,\vec{V})]}{\E_{\vec{V}\sim \calD}[\max_i V_i]}$. 
For this, we need both families to be convex combinations of finitely few such algorithms and distributions.
Unfortunately, this is not necessarily true in general: 
If the $\calD_i$ are continuous, then the set of distinct deterministic algorithms is infinite.
A similar, if less obvious, challenge arises for the sets of $k$-wise-independent distributions.\footnote{For example, consider for $U,V\overset{iid}{\sim} \Uni[0,1]$, the set $\{U,V,a-U-V\ \mod\ 1\}$ for $a\in [0,1]$; this is a set of $k$-wise-independent $\Uni[0,1]$ variables.
However, the vector $(X_1,X_2,X_3)\sim (U,V,a-U-V)$ always sums to $a \mod 1$. Therefore, the family of such joint distributions can only be spanned by uncountably many joint distributions.
}

To overcome this challenge, we show that for any fixed marginals $\calD_1,\dots,\calD_n$, by discretization and truncation, the competitive ratio for both correlation-blind and correlation-aware algorithms can be witnessed, up to vanishingly small terms, by one of finitely many joint distributions. As a first step, we show that this holds for finite-support marginals.

\begin{restatable}{lem}{disretization}\label{lem:finite-support}
    Fix $\eps>0$. For any marginals $\calD_1,\dots,\calD_n$\footnote{Assume that 
$0<\max_i\mathbb E[V_i]<\infty.$
If some $\mathbb E[V_i]=\infty$, selecting that item gives infinite
expected reward; if $\max_i\mathbb E[V_i]=0$, then since values are nonnegative, every $V_i=0$
almost surely. These degenerate cases are excluded.}, there exist marginals $\calD'_1,\dots,\calD'_n$ with finite supports so that if a correlation-blind competitive ratio of $\beta$ is possible given $\calD'_1,\dots,\calD'_n$, then a correlation-blind competitive ratio of $\beta(1-\eps)$ is possible given $\calD_1,\dots,\calD_n$.
\end{restatable}

The next lemma, whose proof is deferred to \Cref{app:meta}, allows us to assume that the family of joint distributions and algorithms are a convex combination of finitely many such.
For the distributions, this follows by the polyhedral description of the probability simplex intersected with the marginal and $k$-wise-independence constraints; for deterministic algorithms, whose mixtures give all randomized algorithms, this follows by the finite number of histories. 

\begin{restatable}{lem}{finite} \label{lem:finite-sets}
    If $\calD_1,\dots,\calD_n$ have finite support, then all distributions $\calD\in \kI$ and algorithms run on such distributions are convex combinations of a finite number of joint distributions and (deterministic) algorithms, respectively.
\end{restatable}

We are now ready to apply Von Neumann's minimax principle and prove \Cref{thm:blind-aware-prophet}:

\begin{proof}[Proof of \Cref{thm:blind-aware-prophet}]
    Fix marginals $\mathcal{D}_1,\ldots,\mathcal{D}_n$ and $\eps>0$.
    By \Cref{lem:finite-support}, there are finite-support marginals
    $\mathcal{D}'_1,\ldots,\mathcal{D}'_n$ such that any competitive ratio
    achievable given $\mathcal{D}'_1,\ldots,\mathcal{D}'_n$ transfers to
    $\mathcal{D}_1,\ldots,\mathcal{D}_n$ with a factor of $(1-\eps)$ loss.
    Fix these finite-support marginals. By \Cref{lem:finite-sets}, there
    are finitely many deterministic algorithms $\calA_1,\ldots,\calA_s$ and feasible joint
    distributions $\calD^{(1)},\ldots,\calD^{(m)}$ such that
    every randomized algorithm for any $\calD'\in \kI$ is a mixture of the $\calA_i$, and every
    feasible joint distribution $\calD'\in \kI$ (with marginals $\calD'_1,\dots,\calD'_n$) is a mixture of the $\calD^{(j)}$.

    Since $\E_{\vec{V}\sim \calD^{(j)}} [\max_i V_i]\geq \max \E[V_i] > 0$, we may assume that $\E_{\vec{V}\sim \calD^{(j)}} [\max_i V_i] > 0$. Define 
    \[
        P_j :=
        \mathbb{E}_{\vec V\sim\calD^{(j)}}[\max_i V_i],
        \qquad
        M_{ij} :=
        \frac{
            \mathbb{E}_{\vec V\sim\calD^{(j)}}
            [\operatorname{val}(\calA_i,\vec V)]
        }{P_j}.
    \]
   We define the bilinear form mapping randomized algorithms $\vec{x}\in\Delta_s$ and mixtures of distributions $\vec{y}\in\Delta_m$ to the expected ratio of the algorithm's value to the hindsight opt: $f(\vec{x},\vec{y}):= \vec{x}^\top M \vec{y}$.
    
    For any fixed randomized algorithm $\calA$,
    its worst-case value-to-OPT ratio on a distribution $\calD'\in \kI$, that is, $\frac{\mathbb{E}_{\vec V\sim\calD'}
            [\operatorname{val}(\calA,\vec V)]}{\mathbb{E}_{\vec V\sim\calD'}[\max_i V_i]}$,
    equals the minimum convex combination of such ratios. Therefore, the best achievable correlation-blind ratio for $\calD'_1,\dots,\calD'_n$ is precisely 
    $\max_{\vec{x}\in\Delta_s}\min_{\vec{y}\in\Delta_m}f(\vec{x},\vec{y}).$
    
    By \Cref{lem:minimax},
    \[
        \max_{\vec{x}\in\Delta_s}\min_{\vec{y}\in\Delta_m}f(\vec{x},\vec{y})
        =
        \min_{\vec{y}\in\Delta_m}\max_{\vec{x}\in\Delta_s}f(\vec{x},\vec{y}).
    \]

    Let $\vec{y}^*\in\Delta_m$ attain the minimum on the right. Define the joint distribution
    \[
        \widehat{\mathcal{D}}:=
        \sum_{j=1}^{m}\mu_j\calD^{(j)},\quad  \textrm{for } \quad \mu_j:=\frac{y^*_j/P_j}{C},
        \quad \textrm{and} \quad 
        C:=\sum_{j=1}^{m}\frac{y^*_j}{P_j}.
    \]
    By linearity, the distribution $\widehat{\mathcal{D}}$ has the same
    fixed marginals, and so it is in $\kI$, by \cref{fact:mixture}. Moreover, by definition of $M_{ij}$, $\mu_j$ and $C$, for each deterministic algorithm $\calA_i$,
    \[
    \begin{aligned}
        \frac{
            \mathbb{E}_{\vec V\sim\widehat{\mathcal{D}}}
            [\operatorname{val}(\calA_i,\vec V)]
        }{
            \mathbb{E}_{\vec V\sim\widehat{\mathcal{D}}}[\max_i V_i]
        }
        &=
        \frac{\sum_{j=1}^{m}\mu_jP_jM_{ij}}{\sum_{j=1}^{m}\mu_jP_j} = \frac{\sum_{j=1}^{m}(y^*_j / C) M_{ij}}{\sum_j (y^*_j / C)} = \frac{\sum_{j=1}^{m}(y^*_j / C) M_{ij}}{1/ C} =\sum_{j=1}^{m}y^*_jM_{ij}.
    \end{aligned}
    \]
    Thus, the best (correlation-aware) algorithm's ratio against $\widehat{\mathcal{D}}$ is
    \[
        \max_{i\in[s]}\sum_{j=1}^{m}y^*_jM_{ij}
        =
        \min_{\vec{y}\in\Delta_m}\max_{\vec{x}\in\Delta_s}f(\vec{x},\vec{y}).
    \]

    So, by \Cref{lem:minimax}, the correlation-blind ratio for
    $\mathcal{D}'_1,\ldots,\mathcal{D}'_n$ is at least the correlation-aware ratio for these distributions, which in turn is at least the global optimal
    correlation-aware ratio, $\alpha$. By \Cref{lem:finite-support}, this
    gives a correlation-blind ratio of at least $(1-\eps)\alpha$ for the
    original marginals, $\calD_1,\dots,\calD_n$. Since the original marginals $\calD_1,\dots,\calD_n$ were arbitrary, the optimal correlation-blind competitive ratio  $\beta$ satisfies
    $\beta\geq(1-\eps)\alpha$. Letting $\eps\to0$ gives
    $\beta\geq\alpha$. Together with the trivial inequality $\beta\leq\alpha$, this proves
    $\beta=\alpha$ for prophet inequalities.
    For prophet secretary, the same proof holds after overload notation to let $val(\calA,\vec{V})$ be $\calA$'s expected value on $\vec{V}$ \emph{under uniformly-random order}.
\end{proof}
\subsection{The Online Benchmark: Divergence}\label{sec:online-divergence}\label{sec:gaps}\label{sec:generalPoI}\label{sec:meta}

In this section we prove that (in another sense) correlation blindness comes at a cost: a correlation-blind algorithm, given only marginals $\calD_1,\dots,\calD_n$, must perform poorly compared to the optimal correlation-aware online algorithm on some worst-case joint distribution $\calD$, or ``world'' for short.
Indeed, we show that this poor performance even holds for an \emph{average} world.

To build up some intuition, we start by presenting three warm-ups in \Cref{sec:poi-warmups}: a simple PoI upper bound of $2/3$, which we then tighten to $1/2$, and extend to even near independence.
Extracting the key insights from these warm-ups, in \Cref{sec:poi-meta} we prove our two meta theorems for PoI in pairwise-independent stochastic online optimization.

\subsubsection{Price of Ignorance Warm-ups}\label{sec:poi-warmups}

We start with a simple construction which we use to prove a PoI upper bound of $2/3$. 

\begin{example}
We consider two worlds. In both worlds,
$V_1,V_2\sim \Ber(1/2)$ are i.i.d.~and $V_3=1$. In the $XOR$ world,
$V_4=2\cdot \mathbf 1[V_1\neq V_2]$, while in the $XNOR$ world,
$V_4=2\cdot \mathbf 1[V_1=V_2]$. Both worlds are pairwise independent
\cite{bernstein1946theory}, and induce the same marginals, with $V_4\sim 2\cdot \Ber(1/2)$.
\end{example}

A correlation-aware online algorithm on either of these worlds knows the entire input already after observing  $(V_1,V_2)$, which allows it to select $\max_i V_i$, yielding the prophet's value on this input.

\begin{fact}\label{fact:32-aware}
    For  both worlds $w\in \{XOR,XNOR\}$, the optimal correlation-aware online algorithm $\calA$ achieves an expected value of $\E_w[val(\calA,\vec{V})]= \E_w[\max_i V_i] = 3/2$.
\end{fact}
\begin{proof}
The correlation-aware algorithm $\calA$ knows the world $w$ and therefore after observing
$(V_1,V_2)$ knows whether $V_4=2$. It can thus reject $V_3$ and take $V_4$ whenever the latter is non-zero and hence optimal,
and otherwise accepts $V_3$. 
In either case it accepts $\max_i V_i$, and its expected reward in both worlds $w\in \{XOR,XNOR\}$ is therefore
$\E_w[val(\calA,\vec{V})] = \E_w[\max_i V_i] = \frac{1}{2}\cdot2 + \frac{1}{2}\cdot 1 = 3/2$.
\end{proof}

In contrast, from the perspective of a correlation-blind algorithm on a uniformly-random world, after observing $(V_1,V_2,V_3)$, the variable $V_4$ is distributed $2\cdot \Ber(1/2)$. 
So, this algorithm is indifferent to selecting $V_3=1$ and waiting to select $V_4$.

\begin{fact}\label{fact:1-blind}
    For any correlation-blind online algorithm $\calB$ run on a uniformly-random world $W\sim \Uni(P)$ for $P= \{XOR,XNOR\}$ the possible worlds achieves an expected value at most $$\E_{W\sim \Uni(P)} \E_W[val(\calB,\vec{V})]\leq 1.$$
\end{fact}
\begin{proof}
    Since $V_1,V_2$ are i.i.d.~$\Ber(1/2)$ and $V_3=1$ in both worlds, the correlation-blind $\calB$ cannot determine what world it is faced with by the time it observes $V_3$, and so conditioned on $\calB$'s information, $V_4\sim 2\cdot \Ber(1/2)$ is the average over both worlds. So, for this algorithm, accepting $V_3$ and waiting for $V_4$ both yield expected
    reward at most $1$, and thus $\E_{W\sim \Uni(P)} \E_W[val(\calB,\vec{V})]\leq 1.$
\end{proof}
Putting both facts together, we get the claimed warm-up result.
\begin{cor}
    The PoI of pairwise-independent prophet inequalities is at most $2/3$.
\end{cor}
\begin{proof}
    Fix a correlation-blind algorithm $\calB$ and the optimal correlation-aware algorithm $\calA$. Since the worst-case world is no better than the average one (for the correlation-blind algorithm $\calB$), we have from \Cref{fact:32-aware,fact:1-blind} that
    \[ \min_{w\in P}\frac{\E_w[val(\calB,\vec{V})]}{\E_w[val(\calA,\vec{V})]} \leq \E_{W\sim \Uni( P)}\frac{\E_W[val(\calB,\vec{V})]}{\E_W[val(\calA,\vec{V})]} \leq \frac{1}{3/2} = \frac{2}{3}. \qedhere 
    \]
\end{proof}

The choice of random worlds in this warm-up results in a correlation-blind algorithm effectively observing the bad instance of the classic prophet inequality problem with independent valuations \cite{krengel1978semiamarts}, albeit with $\eps=\frac{1}{2}$.\footnote{The classic construction of \cite{krengel1978semiamarts} has a deterministic value of $1$ followed by a $\frac{1}{\eps}\Ber(\eps)$ variable. At time $t=1$, any online algorithm is indifferent to the deterministic value of one and an expected value of one, and so $\E[val(\calA,\vec{V})]\leq 1$. In contrast, the offline algorithm can guarantee a value of $\frac{1}{\eps}\cdot\eps + 1\cdot (1-\eps) = 2-\eps$ by accepting the high-variance value $V_2$  when it is non-zero and the safe backup value $V_1=1$ the remaining $1-\eps$ fraction of the time.} This hints at a more general approach, which we explore below.

\begin{restatable}{lem}{poiinterface}\label{lem:poi-interfacte}
    Fix $\eps\in (0,1)$ and $k\in \mathbb{N}$. Let $\calF \subseteq \kI$ be a family of worlds (joint distributions) with marginals $V_1,\dots,V_{n-2}\leq 1$, $V_{n-1}=1$, and $V_n\sim \frac{1}{\eps}\cdot \Ber(\eps)$, with $(V_1,\dots,V_{n-2})$ equally distributed for all $\calD\in \calF$, such that: 
        \begin{enumerate}[label=(\arabic*)]
        \item \label{prop:1/2fixed} for any fixed world, $V_1,\dots,V_{n-2}$ determine $V_n$, while 
        \item \label{prop:1/2random} 
        for random world: 
        there exists some good event $\calG$ determined by $V_1,\dots,V_{n-2}$ such that $\Pr[\calG]\geq 1-\eps^2$ and with probability one when $\calG$ occurs,
        $\E_{\calD\sim \Uni(\calF)} [\E_\calD[V_n \mid V_1,\dots,V_{n-2}]] \leq 1+\eps$.
        \end{enumerate}
    Then, the PoI of $k$-wise-independent prophet inequalities is at most $1/2+3\eps$.
\end{restatable}
The proof, deferred to \Cref{app:meta}, uses that Property \ref{prop:1/2fixed} implies that a correlation-aware algorithm always knows after observing $V_1,\dots,V_{n-2}$ what the value of $\max_i V_i \in \{V_{n-1},V_{n}\}$ is, and hence may always select $\max_i V_i$, and get the same expected value  as the prophet, $\E[\max_i V_i]= 2-\eps$.
Property \ref{prop:1/2random}, in contrast, implies that with probability $1-\eps^2$, a correlation-blind algorithm's value on a randomly-chosen world (and hence also on the worst-case world) has expected value at most $1+\eps$, with another $\eps^2\cdot \frac{1}{\eps}=\eps$ gain in expectation from the low-probability event. Thus, the PoI is at most $\frac{1+2\eps}{2-\eps}\leq 1/2+3\eps$.

Properties \ref{prop:1/2fixed}  and \ref{prop:1/2random}  can be achieved by the following construction.

\begin{restatable}{example}{halfexample}\label{example:1/2}
Fix a pairwise-independent distribution $\calD$ over $r$ many $\Ber(\eps)$, with only an even number of non-zeros in any realization (e.g., a special case of \Cref{lem:unfirom-T-subsets}).
Reveal the first $r-1$ variables of many independent copies of $\calD$, followed by $V_{n-1}=1$, and finally let the last variable $V_n$ be the $r^{th}$ variable of a designated copy of $\calD$, scaled up by a $\frac{1}{\eps}$ factor. The worlds correspond to the copy of $\calD$ from which $V_n$ (times $\eps$) is sampled.
\end{restatable}

To see that \Cref{example:1/2} satisfies Property \ref{prop:1/2fixed}, recall that the distribution $\calD$ only outputs an even number of non-zeros, and so $V_n$ is non-zero iff the parity of the other variables from its copy of $\calD$ is odd. Thus,  $V_n$ is determined by $V_1,\dots,V_{n-2}$.  
For Property \ref{prop:1/2random}, by Chernoff bounds, w.h.p., some $p \leq \eps(1+\eps)$-fraction of the copies of $\calD$ have an odd number of non-zeros in their first $r-1$ values. This is event $\calG$, and when $\calG$ occurs, under a random world, $V_{n}=\frac{1}{\eps}\cdot \Ber(p)$ for $p\leq \eps(1+\eps)$, and so $\E_{\calD\sim \Uni(\calF)} [\E_\calD[V_n \mid V_1,\dots,V_{n-2}]] \leq \frac{1}{\eps} \cdot p \leq 1+\eps$.

We flesh out the above in \Cref{app:poi}, from which we obtain the following theorem.

\begin{restatable}{thm}{poihalf}\label{thm:poi-on-pi-pi}
    The PoI of pairwise-independent prophet inequalities is at most $1/2$.
\end{restatable}

In the same appendix we show that essentially the same PoI holds for \emph{nearly-independent}, $k$-wise-independent prophet inequalities, for any $k=n-\omega(1)$:

\begin{restatable}{thm}{optontighter}\label{thm:k-wise-opton-tighter}
    Fix $\eps\in (0,1)$ with $1/\eps\in \mathbb{Z}$. Then, the PoI of $k$-wise-independent prophet inequalities is at most $1/2+\eps$ for instances with $n$ variables and $k=n-\Omega(\frac{\log(1/\eps)}{\eps^3})$ sufficiently~small.
\end{restatable}

Having built some intuition, we return to pairwise-independent prophet inequalities (and stochastic online optimization more broadly). Generalizing and extending this section, in the following we prove meta theorems showing that for such problems, their PoI is upper bounded by their competitive ratio.

\subsubsection{Price of Ignorance Meta Theorem}\label{sec:poi-meta} 

The main contribution of this section is a generalization and strengthening of the above PoI results, for stochastic online maximization more broadly. 
We start by defining this more general setup. (The wary reader may keep prophet inequalities in mind and ignore this generalization, but keep in mind that in this section, for prophet inequalities we use $OPT(\vec{V})=\max_i V_i$, or $OPT$ for short.)

\begin{Def}
A \emph{finite-horizon stochastic online maximization problem $\Pi$} consists of $n<\infty$ marginal distributions $\calD_1,\dots,\calD_n$, with the joint distribution possibly correlated. 
At each round $i$, an algorithm $\calA$ observes $V_i\sim \calD_i$; Algorithm $\calA$ then chooses---possibly randomly---a feasible action $a_i$ (possibly null, which has no effect on the algorithm's gain), subject
to feasibility constraints depending only on prior observations and actions. 
The algorithm's expected gain on a sequence of observations $\vec{V}=(V_1,\dots,V_n)$ is denoted by $\mathrm{val}(\calA,\vec{V})\geq 0$.
We denote the offline optimal feasible action vector's value by $\mathrm{OPT}(\vec{V})\geq 0$, or $OPT$ for short when $\vec{V}$ is clear from context.
\end{Def}

In the context of prophet inequalities (even beyond the basic single-item problem), null actions correspond to rejecting a value, which indeed has no effect on the algorithm's gain.

The mild property we will use for our PoI meta theorems is the following.

\begin{Def}
A stochastic online maximization problem $\Pi$ \emph{admits null-signal padding} if one can add to any instance of $\Pi$ some non-constant distributions $\calD'_1,\dots,\calD'_k$ (these may precede, follow, or be interspersed between, the original observations $\calD_1,\dots,\calD_n$, and may be correlated with them, too, in any prescribed manner), yielding a new instance satisfying: 
(1) taking null actions on $V'_i\sim \calD'_i$ for all $i$ is feasible, regardless of actions taken on all $V_j\sim \calD_j$, and 
(2) taking non-null actions on any subset of $\{V'_i\sim \calD'_i\}$ may increase $val(\calA,\vec{V})$ by an arbitrarily small amount, and (3) $\calD'_i$ take on any prescribed discrete support.
\end{Def}
\begin{rem}
    Null-signal padding is common to many maximization problems, such as prophet inequalities: for linear objectives, this can be achieved by giving the added marginals arbitrarily small marginal gain to the objective, say by arbitrarily scaling down values one would wish to encode.
\end{rem}

In the previous section, we showed that specifically for prophet inequalities, the competitive ratio of the independent setting upper bounds the PoI. 
In this section, we prove that for stochastic online optimization generally, the PoI is upper bounded by the competitive ratio of the pairwise-independent setting. 
This generally results in strictly tighter bounds on PoI, as the competitive ratio under pairwise independence can be strictly worse than under full independence, e.g., for matroid prophet inequalities \cite{dughmi2024limitations}, and as we show in \Cref{sec:CRgap}, already for single-item prophet inequalities.

We are now ready to upper bound the PoI---defined syntactically in \Cref{def:poi}---in terms of the competitive ratio (of pairwise-independent settings). 

\begin{thm}[Meta-theorem for PoI]\label{thm:meta-poi}
Let $\Pi$ be a finite-horizon stochastic online optimization problem
that admits null-signal padding. Suppose that the optimal competitive ratio for $\Pi$ under pairwise independence is at most $\alpha$, as witnessed by a finite-support pairwise-independent joint distribution $\calD$ with bounded optimum $OPT(\vec{V}) \leq B$.
Then, the price of ignorance of $\Pi$ under pairwise independence is at most $\alpha$.
\end{thm}

\begin{proof}
    Let $\calD$ be a pairwise-independent joint distribution with finite support and bounded value for problem $\Pi$ such that $\E_\calD[val(\calA,\vec{V})]\leq \alpha\cdot \E_\calD[OPT(\vec{V})]$ for any online algorithm $\calA$.
    We create a new pairwise-independent distribution as follows: First, for some large $C$ to be chosen later, we sample $C$ vectors $\vec{Y}^{(1)},\dots,\vec{Y}^{(C)} \overset{iid}{\sim} \calD$.
    For a fixed bijection $enc$ mapping vectors in the support of $\calD$ to $\mathbb{Z}_m$ for $m\triangleq |\mathrm{supp}(\calD)|$, we sample for each $c\in [C]$ a distribution of \Cref{lem:k-wise-distribution} with $4$ variables:
    \begin{align*}
    & X^{(c)}_1,X^{(c)}_2\overset{iid}{\sim} \textrm{Unif}(\mathbb{Z}_{m}),  \qquad \textrm{independently across $c$ and independently of $\vec{Y}^{(1)},\ldots,\vec{Y}^{(C)}$}\\ & X^{(c)}_4 \triangleq enc(\vec{Y}^{(c)}), \\
    & X^{(c)}_3 \triangleq X^{(c)}_4 - (X^{(c)}_1 + X^{(c)}_2) \;(\textrm{mod } m).
    \end{align*}
    The first $3C$ values revealed, $V_1,\dots,V_{3C}$ are (scaled-down) null-signal padding, signaling $X^{(c)}_1,X^{(c)}_2,X^{(c)}_3$ for all $c\in [C]$, of the form $X^{(c)}_i/L$ for some arbitrarily large $L$.
    Finally, for some $c^*\in [C]$, we let $V_{3C+i} = Y^{(c^*)}_i$ for all $i\in [n]$.

    We show that this joint distribution is pairwise independent. For the first $3C$ variables, this follows from \Cref{fact:closure-props} part \eqref{prop:k-products}, independence of $\vec{Y}^{(1)},\dots,\vec{Y}^{(C)} \overset{iid}{\sim} \calD$, and hence independence of $\vec{X}^{(c)}$, which are pairwise independent vectors, by \Cref{lem:k-wise-distribution}.
    Any two variables $V_{3C+i},V_{3C+j}$ for $i\neq j$ are independent since $\vec{Y}^{(c^*)}$ is pairwise independent. 
    Finally, by \Cref{fact:closure-props}, part \ref{prop:k-times-constants}, any variable $\vec{X}^{(c)}_i$ for $i<4$ is independent of $V_{3C+j}=Y^{(c^*)}_j$ for any $j\in [n]$.

    Next, we note that since the encoding is invertible and $X^{(c)}_1,X^{(c)}_2,X^{(c)}_3$ determine $X^{(c)}_4 = enc(Y^{(c)})$ (by \Cref{lem:k-wise-distribution}), they also determine $\vec{Y}^{(c)}$. Consequently, a correlation-aware algorithm $\calA$, who in particular knows $c^*$, knows all the non-null values, and hence always gets value $OPT$ (using that $\calA$ can take null actions on the first $3C$ observations $V_1,\dots,V_{3C}$), and thus gets an expected value of $\E_\calD[OPT]$).
    
    In contrast, a correlation-blind algorithm $\calB$ does not know $c^*$, which we assume is the worst-case choice $c^*\in [C]$ for this algorithm. 
    For any transcript $T$ of the null-padding stage, such an algorithm gets value which is no worse than the value the algorithm gets over a uniformly-random choice of $c\in [C]$. (This corresponds to the random world in the warm-up examples). For its worst-case $c\in [C]$, the algorithm gets:
    \begin{align*}
        \min_{c\in [C]} \E_c[val(\calB,\vec{V})] & = \min_{c \in [C]} \E_T[\E_c[val(\calB,\vec{V})]] \\
        & \leq \E_{c\sim \textrm{Unif}([C])}[\E_T[ \E_c[val(\calB,\vec{V})]]] \\
        & = \E_T[\E_{c\sim \textrm{Unif}([C])} \E_c[val(\calB,\vec{V})]].
    \end{align*}
    Above we commute finite expectations (by boundedness).
    The RHS is then precisely an algorithm's gain on an instance of the original witness, but with joint distribution equal to the empirical distribution $\widehat{\calD}$ determined by the transcript $T$ of the null-signal padding phase.
    Let $\calB_T$ be the algorithm given this transcript $T$.
    Then, by  \Cref{lem:TVbdedvalues,lem:TV-empirical}, and since for $\vec{V}'=(V_{3C+1},\dots,V_{3C+n})$ the vector of the non-padded values $val(\calB,\vec{V})\leq OPT(\vec{V}') + \delta\leq B+\delta$ always for $\delta$ the (vanishing) marginal gain from taking actions on the null-padding variables, by definition, the expected gain of $\calB$ on the witness under the empirical distribution $\widehat{\calD}$ and under the real distribution $\calD$ are close:
    \begin{align*}
    \E_T[\E_{\widehat{\calD}}[val(\calB,\vec{V})]] & \leq \E_T[\E_{\calD}[val(\calB_T,\vec{V})] + 2 B\cdot d_{TV}(\calD,\widehat{\calD})] & \textrm{\Cref{lem:TVbdedvalues}} \\
    & = \E_T[\E_{\calD}[val(\calB_T,\vec{V})]] + 2 B\cdot \E_T[d_{TV}(\calD,\widehat{\calD})] \\ 
    & \leq \E_T[\E_{\calD}[val(\calB_T,\vec{V})]] + 2B \cdot \frac12\sqrt{\frac{|\textrm{supp}(\calD)|}{C}} & \textrm{\Cref{lem:TV-empirical}} \\
    & \leq \alpha\cdot \E_\calD[OPT(\vec{V}')] + \delta +o(1),
    \end{align*}
    where the last inequality used that $B$ is finite, $C$ is large, and the hypothesis regarding competitive ratio achievable under $\calD$.
    The theorem then follows by our preceding observation that an optimal correlation-aware algorithm $\calA$ always achieves at least $OPT(\vec{V})$ and hence $\calA$ has expected gain $\E_\calD[val(\calA,\vec{V})]\to \E_\calD[OPT(\vec{V})]$.
\end{proof}

The upper bound of $1/2$ can be obtained by plugging in the classic tight bound for fully-independent  prophet inequalities \cite{krengel1978semiamarts}.
Combining our meta theorem with our stronger upper bound for competitive ratio for pairwise-independent prophet inequalities (\Cref{thm:competitive-ratio-gap}), we obtain the following:

\begin{cor}
    The PoI of pairwise-independent prophet inequalities is at most $\frac{525}{1109}\approx 0.473$. 
\end{cor}

\begin{rem}
    For additive (i.e., linear) objectives, the assumption of discrete support of each variable is without loss of generality: for any $\eps>0$, by rounding non-zero values in the support to powers of $1+\eps$ we can impact the ratios by a $(1\pm \eps)$ factor using a distribution of support size $O(\eps^{-1}\log\Delta)^n$ for $\Delta$ the aspect ratio. The details are standard, and we omit these.
\end{rem}

In \Cref{app:meta} we extend this type of meta theorem to random-order arrivals. At a high level, this is obtained by taking many copies of the null-signal padding gadgets. One of these will occur (w.h.p) before any of the values of interest, and therefore the correlation-aware again is effectively the prophet, while the online algorithm doesn't know these null-padding items' location, and again gains no information. Formally, we show:

\begin{restatable}{thm}{metaro}(Meta-theorem for RO PoI)\label{thm:meta-ro-poi}
Let $\Pi$ be a finite-horizon stochastic online optimization problem
that admits null-signal padding (not only in prefixes), and for which an online algorithm knowing all values can obtain value $OPT$ regardless of arrival order. Suppose that the optimal competitive ratio for $\Pi$ under random order and pairwise independence is at most $\alpha$, as witnessed by a finite-support, bounded value distribution.
Then, the price of ignorance of $\Pi$ under {\color{blue}random order} and pairwise independence is at most $\alpha$.
\end{restatable}

The best known competitive ratio upper bound for the prophet secretary problem under full independence is $0.7235$  \cite{giambartolomei2023prophet}. In contrast, in \Cref{thm:prophetsecretary} we prove that the optimal ratio under pairwise-independence is at least $\crroAlg$ . Therefore, \Cref{thm:meta-ro-poi} implies the following.
\begin{cor}
        The PoI of pairwise independent prophet secretary is in the range $[\crroAlg, 0.7235]$.
\end{cor}

We note that the upper bound above is in stark contrast with the fully-independent setting, for which a PTAS (i.e., $1-\eps$ approximation in $\poly(n)$ time for any constant $\eps>0$) is known for the optimal online algorithm \cite{dutting2023prophet}.

\section{Pairwise Independence is Harder than Independence}\label{sec:CRgap}

In this section we prove competitive ratio upper bounds (impossibility) for pairwise-independent prophet inequalities, showing that pairwise independence results in a quantitatively harder problem than full independence. Formally, we prove the following.

\begin{restatable}{thm}{compratio}\label{thm:competitive-ratio-gap}
    No (correlation-aware) online algorithm is better than $\frac{525}{1109}\approx \crub$-competitive for pairwise-independent prophet inequalities.
\end{restatable}

Before presenting the proof, we provide some intuition for the construction: in fully-independent settings, in the bad construction with $\vec{V}\sim (1,\frac{1}{\eps}\Ber(\eps))$, there is one ``decision time'' for which online algorithms get the same value (in expectation) from accepting or rejecting.
As we will see, for pairwise independent settings, we can make the online algorithm have two such times, by revealing a value of one, then some intermediate-value items, followed by a high-valued item which conditioned on intermediate-value arrivals is not worth waiting for (in expectation). We now proceed to provide the construction and formal analysis.

    \begin{proof}
Fix $k\ge2$ and $0 < q \leq 1- \frac{1}{k}$. Let $\vec{X}=(X_1,\ldots,X_k)$ and $Z$
have joint distribution
\begin{align*}
\Pr[\vec{X}=\vec{0},Z=0] &= \frac{k-1}{k^2},\\
\Pr[\vec{X}=\vec{1},Z=0] &= \frac1{k^2},\\
\Pr[\vec{X}=\vec{e}_i,Z=0] &= \frac{k-1}{k^2}-\frac{q}{k}, \;\qquad i\in[k],\\
\Pr[\vec{X}=\vec{e}_i,Z=1] &= \frac{q}{k}, \qquad \qquad \qquad i\in[k],
\end{align*}
for $\vec{e}_i$ the $i^{th}$ standard basis vector.
Using \Cref{lem:unfirom-T-subsets}, it is easy to verify that $X_1,\ldots,X_k$ and $Z$ are pairwise independent, with marginals $1/k$ and $q$, respectively.
Consider a sequence of $n=k+2$ values,
\[
(V_1,\dots,V_n) = (1,\; aX_1,\;aX_2,\ldots,aX_k,\; \frac{c}{q}\cdot Z),
\]
where $a=\Pr[\vec{X}\neq \vec{0}]^{-1}$ and $c=\big(1-\frac{1}{k}\big)\cdot a$. By \Cref{fact:closure-props}, the vector $\vec{V}$ is pairwise independent.

We first prove that the optimum online algorithm has value at most one. For this, we show that its continuation value on each $a$ observed is at most $a$.
First, if the algorithm observes that $V_2 = a$ (i.e., $X_1=1$), its continuation value $ALG_i$ obtained by skipping $V_i$ satisfies
$$\E[ALG_2 \mid X_1 = 1] \leq \frac{c}{q}\cdot \Pr[Z=1\mid X_1 = 1] + a\cdot \Pr[\vec{X} = \vec{1} \mid X_1 = 1] = c + a\frac{1}{k} = a.$$
Similarly, if the algorithm observes that $V_{i+1} = a$ (i.e., $X_i=1$) and $V_1=1,V_2=\dots=V_{i}=0$, then
its continuation value satisfies
$$\E[ALG_{i+1} \mid X_i = 1, X_1=\dots=X_{i-1}=0] \leq \frac{c}{q}\cdot \Pr[Z=1\mid \vec{X} = \vec{e}_i] = (c/k)/\left(\frac{1}{k}-\frac{1}{k^2}\right) = a.$$
We conclude that there exists an optimal policy that accepts a, and rejecting a cannot improve the value. Consequently, and since $\max_{i>1}V_i \neq 0$ iff $\vec{X}\neq \vec{0}$, if this optimal online algorithm skips $V_1$, then its gain is $a\cdot \Pr[\vec{X}\neq \vec{0}] = 1$. That is, this algorithm's expected gain is exactly $\E[ALG]=1$.

In contrast, as $q$ tends to zero, the optimum offline algorithm has value 
$$\lim_{q\to 0}\E\left[\max_i V_i\right] = \lim_{q\to 0} \Pr[\vec{X}=\vec{0}] + a\cdot \Pr[\vec{X}\neq \vec{0}, Z=0] + \frac{c}{q}\Pr[Z=1] = \Pr[\vec{X}=\vec{0}] + 1 + c.$$
This is maximized by taking $k=5$, for which $\Pr[\vec{X}=\vec{0}] = \frac{4}{25}$ and so $a=\Pr[\vec{X}\neq \vec{0}]^{-1} = \frac{25}{21}$ and $c=\big(1-\frac{1}{k}\big)a = \frac{20}{21}$, giving
$$\Pr[\vec{X}=\vec{0}] + 1 + c = \frac{4}{25} + 1 + \frac{20}{21} = \frac{1109}{525}.$$

We conclude that any online algorithm $ALG$ has competitive ratio at most \begin{align*}
\lim_{q\to 0} \frac{\E[ALG]}{\E[\max_i V_i]} & \leq 1\bigg/\frac{1109}{525} = \frac{525}{1109}. \qedhere \end{align*}
\end{proof}

Having ruled out an approximation of $1/2$ against the prophetic offline benchmark, we turn to studying the price of ignorance with respect to the optimal online benchmark.
\section{Pricing-Based (Blind) Algorithms}\label{sec:new-algos}
In this section we give our new threshold-based pairwise-independent prophet inequality algorithms.
We start with a warm-up in \Cref{sec:threshold-warm-up}, slightly refining and generalizing the analysis of \cite{caragiannis2021relaxing}, who show that this approach gives a ratio of $\frac{3-\sqrt{5}}{
2}\approx 0.382$. Our tighter analysis gives competitive ratios of $\sqrt{2}-1$ and $\frac{1}{2}$ for adversarial- and random-order arrivals, respectively.
Building on this warm-up, in \Cref{sec:threshold-improved} we show that a single \emph{random} threshold allows us to break both barriers. 

\paragraph{Setup.} Throughout the section we assume---for notational simplicity---that the distributions $\calD_1,\dots,\calD_n$ are continuous. As is standard, by adding infinitesimally small independent random perturbations (preserving pairwise independence), single-threshold algorithms under continuous distributions imply the same bounds for threshold algorithms with random tie-breaking \cite{correa2019recent}. 
Given this (notation-)simplifying assumption of continuity, for each $S\leq 1$, there exists some $\tau\geq 0$ so that $\sum_{i}p_i = S$, for $p_i := \Pr[V_i\geq \tau]$.
We turn to analyzing the expected gain $\E_\calD[val(\calA_\tau,\vec{V})] = \E_\calD[V_t]$ of an algorithm $\calA_\tau$ accepting the first value $V_t\geq \tau$ ($V_t=0$ if no such value exists). We analyze its gain as a function of $\tau$ and $S=S(\tau)$, whose choice we  optimize below.

\subsection{A Warm-Up Single-Threshold Algorithm}\label{sec:threshold-warm-up}

We first restate and prove a lemma of \cite{caragiannis2021relaxing} bounding the algorithm's \emph{excess} above the threshold, $\E[(V_t-\tau)^+]$, in the process also noting that this lemma's bound improves under random order. 

We start with the standard upper bound on the prophet's gain in terms of thresholds, with a proof inlined in the lemma's statement. (We will later fully prove a generalization of this lemma.)

\begin{lem}\label{lem:prophet}
    For any threshold $\tau$, we have 
    $$\E_\calD[\max_i V_i] \leq \tau + \E_\calD[\max_i (V_i-\tau)^+] \leq \tau + \sum_i \E_\calD[(V_i-\tau)^+].$$
\end{lem}

First, to lower bound the threshold's contribution to the algorithm's objective, we lower bound the algorithm's probability of accepting some value (at least as high as $\tau$). The following lemma and proof  improves and simplifies the bound and analysis of \cite[Lemma 1]{caragiannis2021relaxing}.
\begin{lem} \label{lem:pi-threshold-stop}
    $\Pr[\max_i V_i\geq \tau] \geq S-\frac{S^2}{2}$.
\end{lem}
\begin{proof}
By the Bonferroni inequality, pairwise independence, and $S^2 \geq 2 \sum_{i < j} p_i p_j$:
\begin{align*}
\Pr_{\calD} \left[\bigcup_i (V_i\geq \tau) \right] & \geq \sum_i \Pr_{\calD} [V_i\geq \tau] - \sum_{i < j} \Pr_{\calD} [V_i,V_j\geq \tau] = \sum_i p_i-\sum_{i<j}p_ip_j \ge S-\frac{S^2}{2}.   \qedhere
\end{align*}
\end{proof}

Next, the following lemma for adversarial arrivals is due to  \cite{caragiannis2021relaxing}, and bounds the algorithm's \emph{excess} above the threshold, $\E[(V_t-\tau)^+]$. In \Cref{app:algo} we recreate its proof and note that it can  be refined to give better bounds under random order.

\begin{restatable}{lem}{algexcess}\label{lem:pi-threshold-surplus}
For any threshold $\tau$, and for uniformly random order $\sigma$ independent of the values:
\begin{align*}
\E_{\calD} \left[(V_t-\tau)^+\right]
& \geq
(1-S)\cdot \sum_i \E_{\calD} \left[(V_i-\tau)^+\right],\\
\E_\sigma \left[\E_{\calD} \left[(V_t-\tau)^+\right]\right]
& \geq
(1-S/2)\cdot \sum_i \E_{\calD} \left[(V_i-\tau)^+\right].
\end{align*}
The first bound holds even against the almighty adversary, which can re-order $\vec{V}$ after it is realized.
\end{restatable}

The preceding lemmas together give the following guarantees for the single-threshold algorithm, using that $V_t \geq \tau \cdot \mathds{1}[V_t\geq \tau] + (V_t - \tau)^+$ pointwise.
\begin{restatable}{lem}{singlethreshvalue}\label{lem:single-threshold-pi}
    Even against the almighty adversary,
    \[
        \E_{\mathcal D}[V_t]
        \geq
        \left(S-\frac{S^2}{2}\right)\tau
        +(1-S)\sum_i\E[(V_i-\tau)^+]
        \geq
        \min\left\{S-\frac{S^2}{2},\,1-S\right\}
        \E_{\mathcal D}[\max_i V_i].
    \]
    For uniformly random order $\sigma$, independent of the
    values, then
    \[
        \E_{\sigma}\left[\E_{\mathcal D}[V_t]\right]
        \geq
        \left(S-\frac{S^2}{2}\right)\tau
        +\left(1-\frac S2\right)
          \sum_i\E[(V_i-\tau)^+]
        \geq
        \min\left\{S-\frac{S^2}{2},\,1-\frac S2\right\}
        \E_{\mathcal D}[\max_i V_i].
    \]
\end{restatable}

Instantiating this lemma immediately implies the following competitive ratios.

\begin{cor}\label{cor:single-threshold}
    For $\tau$ so that
    $\sum_i\Pr[V_i\geq\tau]=2-\sqrt{2}$ (even against the almighty adversary),
    \[
        \E_{\mathcal D}[val(\calA_\tau,\vec{V})]
        \geq
        (\sqrt{2}-1)\,
        \E_{\mathcal D}[\max_i V_i].
    \]
    For uniformly random arrival order $\sigma$ independent of $\vec{V}$, choosing $\tau$ so that
    $\sum_i\Pr[V_i\geq\tau]=1$ gives
    \[
        \E_{\sigma}\E_{\mathcal D}[val(\calA_\tau,\vec{V})] \geq 
        \frac12\,
        \E_{\mathcal D}[\max_i V_i].
    \]
\end{cor}

\begin{cor}
    Combined with the reduction of \cite[Theorems 7.2 \& 7.3]{dughmi2024limitations}, \Cref{cor:single-threshold} improves the best competitive guarantees for matroids satisfying the $\alpha$-partition property.
\end{cor}

Our lower bound on $\E_{\calD}[V_t] = \E_{\calD}[val(\calA_{\tau},\vec{V})]$ from \Cref{lem:single-threshold-pi} is ``unbalanced'', in the following manner: our lower bounds on the gain we get from the threshold and from the excess have a different ratio compared to their corresponding summands $\tau$ and $\sum_i \E[(V_i-\tau)^+]$ in our upper bound on $\E_\calD[\max_i V_i]$.
In this section we chose $S$ to make their coefficients equal. As we will see in the next section, this actually suggests a different route: randomly combining (infinitely many) thresholds.

\subsection{Improved (Random) Threshold Algorithms}\label{sec:threshold-improved}

In fully-independent prophet inequalities, the classic upper bound on the prophet's gain of \Cref{lem:prophet} suffices to achieve tight ($\frac{1}{2}$) competitive ratios. As we show below, the following refinement of this lemma will be useful for pairwise-independent prophet inequalities.

\begin{lem}\label{lem:prophet-improved}
    For any threshold $\tau$, we have 
    $$\E_\calD[\max_i V_i] \leq \E_\calD[\min\{\tau,\max_i V_i\}] + \sum_i \E_\calD[(V_i-\tau)^+].$$
\end{lem}
\begin{proof}
    Let $M=\max_i V_i$. We have pointwise that $M =  \min\{\tau,M\} + (M-\tau)^+$. So, by linearity,
    \begin{align*}
        \E_\calD[\max_i V_i] & = \E_\calD[\min\{\tau,\max_i V_i\}] + \E_\calD[\max (V_i-\tau)^+] \\
        & \leq \E_\calD[\min\{\tau,\max_i V_i\}] + \sum_i \E_\calD[(V_i-\tau)^+].  \qedhere 
    \end{align*}
\end{proof}

\paragraph{Intuition.} Recall that the single threshold algorithm $\calA_\tau$ accepts a value (at least $\tau$) with probability $\Pr_\calD[\max_i V_i\geq \tau]\geq S-\frac{S^2}{2}$, and its excess, $\E[(V_t-\tau)^+]$, is at least $1-S$ times $\sum_i \E[(V_i-\tau)^+]$.
Taking smaller $S$ gives a better ``coverage'' of the term  $\sum_i \E[(V_i-\tau)^+]$, and lower  ``coverage'' of $\tau$. However, the refined bound of \Cref{lem:prophet-improved} allows us to replace $\tau$ by an easier benchmark to cover, namely $\E_\calD[\min\{\tau,\max_i V_i\}]$. We can do so by potentially accepting a lower value $\tau'$.
A lower threshold of $u$ implies higher probability of crossing the threshold, $\Pr_\calD[\max_i V_i\geq u]$, but lower value $u$ obtained.
However, if we select the threshold $u$ with inversely-small probability in $u$, this will contribute a value proportional to $\int_{u\leq \tau} \frac{1}{u}\cdot u\Pr[\max_i V_i\geq u]\;du = \int_{u\leq \tau} \Pr[\max_i V_i\geq u] \; du = \E[\min\{\tau,\max_i V_i\}]$.
As we will see, the following algorithm (which at first glance is not immediately related to the above informal intuition), will achieve this goal, and a higher competitive ratio:\\

\noindent\fbox{%
  \parbox{\dimexpr\linewidth-2\fboxsep-2\fboxrule\relax}{%
  \textbf{\underline{The improved algorithm.}}
    Let $S\in(0,2-\sqrt{2})$, and set
\[
    b=\frac{S-\frac{S^2}{2}}{1-S},
    \qquad
    c=\left(
        \frac{1}{1-S}
        +\ln\left(1/b\right)
    \right)^{-1}.
\]
Choose $\tau$ so that $\sum_i p_i=S$, for $p_i = \Pr[V_i\geq \tau]$. \\
With probability
$c\cdot \ln(1/b)$, draw $U\sim\Uni[0,1]$ and set
$T=\tau \cdot b^U$; otherwise, set $T=\tau$. 
  }%
}
\\

This algorithm is well-defined, since $c\cdot \ln(1/b) = \frac{\ln (1/b)}{\frac{1}{1-S}+\ln (1/b)}\in [0,1].$

The following fact asserts that this simple algorithm implements the intuition discussed above.

\begin{fact}\label{lem:multi-thresh-probs}
    The density of $T$ in $[b \tau,\tau)$ is $f_T(t)=c/t$ and $\Pr[T=\tau] = c/(1-S)$.
\end{fact}
\begin{proof}
    For the discrete value $T=\tau$, this follows from the definition of $c$.
    For the continuous range, conditioning on choosing $T=\tau b^U$ with $U\sim\mathrm{Uni}[0,1]$, we get that for all $t\in [b\tau,\tau)$, since $b\in (0,1)$:
\[
\Pr[T\le t\mid T=\tau \cdot b^U]
=\Pr\left[U\ge\frac{\ln(t/\tau)}{\ln b}\right]
=1-\frac{\ln(t/\tau)}{\ln b}.
\]
Differentiating gives the conditional density
\[
f_{T\mid T=\tau\cdot b^U}(t)
=\frac{1}{t\ln(1/b)}.
\]
Multiplying by $\Pr[T=\tau \cdot b^U]=c\ln (1/b)$, we get the claimed unconditioned density, $f_T(t)=\frac{c}{t}.$
\end{proof}

Denote the stopping time for threshold $T$ by $ t_T\triangleq \min\{i \mid V_i \geq T\} $. (We let $V_\infty = 0$ by convention, i.e., if no $V_i\geq T$.) 
\begin{lem}\label{lem:multi-threshold-competitiveness}
    The above algorithm is $c(S)$-competitive, even against the almighty adversary.
\end{lem}
\begin{proof}

We already know by \Cref{lem:single-threshold-pi} that for the higher threshold $\tau$'s stopping time $t_{\tau}$ we have (even against the almighty adversary), that
$$\E_\calD[V_{t_{\tau}}]\geq \left(S-\frac{S^2}{2}\right)\cdot \tau+ (1-S) \sum_i \E[(V_i-\tau)^+].$$

Next, for every $b\tau<u<\tau$ and stopping time $t_u$ we also have
$$\mathbb E_\calD[V_{t_u}]\ge u\cdot \Pr_\calD[\max_i{V_i}\ge u],$$ 
even against the almighty adversary. (The algorithm $\calA_u$ gets at least value $u$ whenever $\max_i V_i\geq u$, regardless of arrival order). 
Consequently, and using that $b\leq 1$ by our choice of $S\in (0,2-\sqrt{2})$,
\begin{align*}
    \mathbb E_\calD[V_{t_T}]
    & = \frac {c}{1-S}\mathbb E_\calD[V_{t_\tau}]
        +\int_{b\tau}^{\tau}\frac cu\mathbb E_\calD[V_{t_u}]\,du & \textrm{\Cref{lem:multi-thresh-probs}} \\
    &\ge c\left(
        \sum_i\mathbb E[(V_i-\tau)^+]+b\tau+\int_{b\tau}^{\tau}\Pr_\calD[\max_iV_i\ge u]\,du
    \right)\\
    &\ge c\left(\sum_i\mathbb E[(V_i-\tau)^+]+\mathbb E_\calD[\min\{\tau,\max_iV_i\}]\right) & 1\geq \Pr_\calD[\max_i V_i\geq u] \\
    &\ge c\cdot \mathbb E_\calD[\max_iV_i]. & \textrm{\Cref{lem:prophet-improved}} &  \qedhere 
\end{align*}
\end{proof}

Finally, optimizing $S$ then gives us the following.

\begin{thm}\label{thm:improved-threshold-algo}
    There exists a correlation-blind randomized-threshold algorithm
    for pairwise-independent prophet inequalities that is
    $\crlb$-competitive, even against an almighty arrival-order
    adversary.
\end{thm}
\begin{proof}
    By \Cref{lem:multi-threshold-competitiveness}, this algorithm has competitive ratio (against the almighty adversary) of
\[
    c(S)=  \left(
        \frac{1}{1-S}
        +\ln\left(1/b(S)\right)
    \right)^{-1} =  \left(
        \frac{1}{1-S}
        +\ln\left(\frac{2(1-S)}{S(2-S)}
    \right)\right)^{-1}.
\]
We maximize the above expression for $S\in (0,2-\sqrt{2})$.
Its denominator has derivative
\[
    \frac{d}{dS}\frac{1}{c(S)} = \frac{d}{dS}\left(
        \frac{1}{1-S}
        +\ln\left(\frac{2(1-S)}{S(2-S)}
    \right)\right)
    =
    \frac{S^3-4S^2+6S-2}
         {S(2-S)(1-S)^2}.
\]
The denominator of this derivative is positive throughout the feasible interval.
The numerator $N(S)=S^3-4S^2+6S-2$ is strictly increasing
on $(0,2-\sqrt{2})$, since
\[
    N'(S)=3(S-1)^2+2(1-S)+1>0.
\]
Moreover, $N(0)=-2$ and $N(1/2)=1/8>0$, so $N$ has a unique
root $S_*\in(0,1/2)\subset(0,2-\sqrt{2})$.
Thus $1/c(S)$ decreases before $S_*$ and increases after it,
making $S_*$ the unique maximizer of $c(S)$.
So the unique maximum for $c(S)$
occurs at this root,
$
    S_*\approx 0.4563,
$
yielding
$
    c(S_*)\approx \crlb.
$
\end{proof}

The same approach allows us to obtain improved prophet secretary bounds: \\\\
\noindent\fbox{%
  \parbox{\dimexpr\linewidth-2\fboxsep-2\fboxrule\relax}{%
  \textbf{\underline{The improved prophet secretary algorithm.}}
    Let $S\in(0,1)$, and set
\[
    \alpha=\left(\frac{1}{1-S/2}+\ln\frac1S\right)^{-1}.
\]
Choose $\tau$ so that $\sum_i p_i=S$, for $p_i = \Pr[V_i\geq \tau]$. \\
With probability
$\frac{\alpha}{1-\frac{S}{2}}$ set $T=\tau$; otherwise, draw $U\sim\Uni[0,1]$ and set
$T=\tau \cdot S^U$. 
  }%
}
\\
This algorithm is well-defined, since $\frac{\alpha}{1-\frac{S}{2}} = \frac{\frac{1}{1-\frac{S}{2}}} {\frac{1}{1-\frac{S}{2}}+\ln\frac1S} \in(0,1).$

\begin{fact}\label{lem:multi-thresh-probs-ro}
    The density of $T$ in $[S \tau,\tau)$ is $f_T(t)=\alpha/t$.
\end{fact}
\begin{proof}
   For the continuous range, conditioning on choosing $T=\tau S^U$ with $U\sim\Uni[0,1]$, we get that for all $t\in [S\tau,\tau)$, since $S\in (0,1)$:
\[
\Pr[T\le t\mid T=\tau \cdot S^U]
=\Pr\left[U\ge\frac{\ln(t/\tau)}{\ln S}\right]
=1-\frac{\ln(t/\tau)}{\ln S}.
\]

Differentiating gives the conditional density
\[
f_{T\mid T=\tau \cdot S^U}(t)=\frac{1}{t\ln(1/S)}.
\]
Multiplying $\Pr[T=\tau \cdot S^U]=\alpha\ln(1/S)$, we get the claimed unconditioned density,
$
f_T(t)=\frac{\alpha}{t}.
$
\end{proof}

\begin{lem}\label{lem:multi-threshold-competitiveness-ro}
    The above algorithm is $\alpha(S)$-competitive when the items arrive in
    a uniformly random order independent of their values
\end{lem}

\begin{proof}

By \Cref{lem:single-threshold-pi}, for uniformly-random order $\sigma$, independent of the values, for the 
higher threshold $\tau$'s stopping time $t_{\tau}$, we have that
\[
        \E_{\sigma}\left[\E_{\mathcal D}[V_{t_\tau}]\right]
        \geq
        \left(S-\frac{S^2}{2}\right)\tau
        +\left(1-\frac S2\right)
          \sum_i\E[(V_i-\tau)^+]
    \]

Next, for every $S\tau<u<\tau$ and stopping time $t_u$ we also have
$$\mathbb{E_\sigma}[\mathbb E_\calD[V_{t_u}]]\ge u\cdot \Pr_\calD[\max_i{V_i}\ge u].$$
The bound holds for any fixed arrival order, so averaging over $\sigma$ preserves this bound.
Consequently,
\begin{align*}
        \E_{\sigma}[\E_{\mathcal D}[V_{t_T}]]
    &= \frac{\alpha}{1-\frac S2}
        \E_{\sigma}[\E_{\mathcal D}[V_{t_\tau}]]
        +\int_{S\tau}^{\tau}\frac{\alpha}{u}
          \E_{\sigma}[\E_{\mathcal D}[V_{t_u}]]\,du
        &&\text{\Cref{lem:multi-thresh-probs-ro}}\\
    &\ge \alpha\left(
        \sum_i\E[(V_i-\tau)^+]
        +S\tau
        +\int_{S\tau}^{\tau}
          \Pr_{\mathcal D}\left[\max_iV_i\ge u\right]\,du
    \right)\\
    &\ge \alpha\left(
        \sum_i\E[(V_i-\tau)^+]
        +\E_{\mathcal D}[\min\{\tau,\max_iV_i\}]
    \right)
        &&\Pr_{\mathcal D}[\max_iV_i\ge u]\le1\\
    &\ge \alpha\cdot \E_{\mathcal D}[\max_iV_i].
        &&\text{\Cref{lem:prophet-improved}} \qedhere 
\end{align*}
\end{proof}
Finally, optimizing $S$ then gives us the following.
\begin{thm}\label{thm:improved-threshold-algo-ro}\label{thm:prophetsecretary}
    There exists a correlation-blind randomized-threshold  pairwise-independent prophet secretary algorithm that is
    $\crroAlg$-competitive.
\end{thm}

\begin{proof}
    By \Cref{lem:multi-threshold-competitiveness-ro}, the above algorithm has
    competitive ratio (under a uniformly random arrival order)
\[
    \alpha(S)
    =\left(
        \frac{1}{1-S/2}+\ln\frac1S
    \right)^{-1}.
\]
We maximize this expression for $S\in(0,1)$. The denominator has derivative
\[
    \frac{d}{dS}\frac{1}{\alpha(S)}
    =\frac{1}{2(1-S/2)^2}-\frac1S
    =\frac{-S^2+6S-4}{S(2-S)^2}.
\]
The denominator of this derivative is positive throughout $(0,1)$.
The numerator $N(S)=-S^2+6S-4$ is strictly increasing on $(0,1)$,
since $N'(S)=6-2S>0$. Moreover, $N(0)=-4$ and $N(1)=1$, so $N$ has a
unique root in $(0,1)$, namely
\[
    S_*=3-\sqrt5.
\]
Thus $1/\alpha(S)$ decreases before $S_*$ and increases after
it, making $S_*$ the unique maximizer of $\alpha(S)$. At this
value,
\[
    \alpha(S_*)
    =\left(
        \frac{1+\sqrt5}{2}
        +\ln\left(\frac{3+\sqrt5}{4}
    \right)\right)^{-1}
    \approx \crroAlg. \qedhere 
\]
\end{proof}
\begin{rem}
    We note that the best ratio we get is $\left(\phi+\ln\left(\frac{1}{2}+\frac{\phi}{2}\right)\right)^{-1}$, for $\phi=\frac{1+\sqrt{5}}{2}$ the golden ratio. We do not have a good explanation for this ratio's mysterious appearance in the above bound.
\end{rem}

\subsection{Implications to Mechanism Design}\label{app:mechanism}

In this section we outline our algorithms' implication to mechanism design. These follow the standard connection between $c$-competitive algorithms for prophet inequalities and truthful mechanisms that $c$-approximate the social welfare. 
This connection is well-established \cite{hajiaghayi2007automated,chawla2010multi,kleinberg2012matroid}, and we only present it here to emphasize that this implication continues to hold for pairwise-independent buyers.

The setting is as follows: buyers $b_1,\dots,b_n$ bid values $V_1,\dots,V_n$, respectively, drawn from a pairwise-independent joint distribution. 
The buyers are inspected sequentially (by choice, even if all are known at the same time). 
Upon inspection, each buyer declares some value  $\tilde{V}_i$ for the item on sale. 
A mechanism sells the single item on sale to (at most) one buyer $i$, and charges each buyer a \emph{price} of $p_i$. A buyer's \emph{utility} is their true valuation for the item (if they receive it), minus the cost they were charged, i.e., $\mathrm{util}_i = V_i\cdot \mathds{1}[i \mathrm{\ gets\ item}] - p_i$.
The objective is to maximize the \emph{social welfare}, which is the sum of revenue of the seller and the utility of the buyers, 
$$\E\left[\sum_i \mathrm{util}_i + \sum_i p_i \right] = \E\left[\sum_i V_i\cdot \mathds{1}[i \mathrm{\ gets\ item}]\right].$$ 
Were the buyers to report their values truthfully, the obtained social welfare is precisely equal to the expected value of the buyer to whom the item is sold. 
The reference point is therefore the optimal social welfare, which is simply the familiar prophet's benchmark in the prophet inequality setting,
$$\E\left[\max_i V_i\right].$$

In order to approximate the optimal social welfare and make the auction more transparent and easier to use, the mechanism should also be designed to be \emph{ex-post  dominant-strategy incentive compatible (DSIC)} and \emph{individually rational (IR)}. The former property states that the buyers should (weakly) prefer to report their values truthfully, declaring $\tilde{V}_i = V_i$, as declaring any other values should decrease their expected utility.
The second property implies that it should be in the buyers' interest to participate in the auction, since they can guarantee themselves a non-negative utility. The ex-post part of the condition requires both conditions to hold even if the buyer knows all other buyers' valuations.

The reduction is direct: 
Given a prophet inequality algorithm with fixed threshold $\tau$ and tie-breaking probability $p$, we set a price of $\tau$ and sell the item to the first buyer $i$ whose reported value $\tilde{V}_i$ strictly exceeds $\tau$ or equals $\tau$ while a $p$-biased coin (i.e., a $\Ber(p)$) comes up heads.
We charge this buyer a price of $p_i = \tau$ and charge all other buyers zero.
By the connection noted above, the expected social welfare of this mechanism is precisely the value $\E[V_t]$ for the stopping time $t$ of the posted-price prophet inequality algorithm, and the approximation guarantee follows, provided the buyers report their values truthfully. 
It remains to prove that buyers do indeed prefer to report truthfully (that ex-post DSIC is satisfied) and should want to participate in the auction (that ex-post IR is satisfied). The latter is trivial: regardless of other buyers' reported valuations, if a buyer reports a value of $\tilde{V}_i < \tau$, then $\textrm{util}_i = 0$, so a buyer can always guarantee non-negative utility. We turn to proving ex-post DSIC.

We fix a buyer $i$ and all other buyers' valuations, $\vec{V}_{-i}$. If this vector is such that the item is sold before inspecting buyer $i$, then we have that $\mathrm{util}_i = 0$, so the buyer gains nothing by misreporting their value. Suppose then that with some nonzero probability $q > 0$, the item is not sold before inspecting buyer $i$.
We consider three cases:

Suppose $V_i > \tau$. 
Then if the buyer reports their value truthfully, they obtain an expected utility of $\E[\mathrm{util}_i] = q(V_i-\tau) > 0$. 
The buyer obtains the same utility for any value $\tilde{V}_i > \tau$ they report.
If, however, the buyer reports $\tilde{V}_i \leq \tau$, then $\E[\mathrm{util}_i] \leq p\cdot q(V_i-\tau)$, with a strict inequality, and in fact $\E[\mathrm{util}_i] = 0$ if $\tilde{V}_i < \tau$.
We conclude that the buyer's expected utility does not strictly increase (and in some cases decreases) if they misreport their value.

Suppose next that $V_i = \tau$. 
Then if the buyer reports their value truthfully, they obtain an expected utility of $\E[\mathrm{util}_i] = qp(V_i-\tau) = 0$. 
Since their utility is zero regardless of whether or not they are sold the item (at price $\tau$), the buyer's expected utility does not strictly increase (and in some cases decreases) if they misreport their value.

Finally, suppose that $V_i < \tau$.
Then if the buyer reports their value truthfully, they are not sold the item, and obtain an expected utility of zero, $\E[\mathrm{util}_i] = 0$. 
Since their utility is strictly negative if they are sold the item (at price $\tau$), and zero otherwise, the buyer's expected utility does not strictly increase (and in some cases decreases) if they misreport their value.

Now, if we take a random $\tau$ (chosen independently of the bids), then the obtained (randomized) posted price mechanism is a convex combination of DSIC and IR mechanisms, and so it is universally truthful.

Summarizing the above, we have:

\begin{thm}
    Given an $\alpha$-competitive (randomized) single-threshold algorithm (with tie-breaking) for prophet inequalities with values drawn from joint distribution $\vec{F}$, there exists an ex-post DSIC and IR mechanism that $\alpha$-approximates the optimal social welfare.
\end{thm}

Plugging in our single-threshold prophet inequality and prophet secretary algorithms of \Cref{thm:improved-threshold-algo,thm:improved-threshold-algo-ro}, we obtain the following:
\begin{cor}
    There exist ex-post DSIC and IR robust mechanisms that $\crlb$-approximate and $\crroAlg$-approximate the optimal social welfare in auctions with pairwise-independent buyer valuations under adversarial and random-order (and hence also offline) arrivals, respectively. The adversarial results hold also under unknown order.
\end{cor}

\section{The Cost of Assuming Independence}\label{sec:assuming-independence}

Assuming the values observed $V_i$ are independent of each other, the optimal online algorithm can be solved by backward induction, i.e., via a dynamic program.
Assuming independence is an even simpler modeling assumption than ignoring correlations. 
How robust is this independent modeling assumption?
This question, in the same type of ambiguity set (pairwise-independent distributions with given marginals), has been raised before for mechanism design \cite{gravin2024robustness}.
In this section we explore the cost of over-fitting to the independent setting for prophet inequalities.

On the one hand, we show that such over-fitting is costly: a number of well-studied optimally-competitive algorithms assuming independence suboptimally approximate the optimal online algorithm, achieving ratios even lower than achievable against the stricter optimal offline benchmark (\Cref{sec:overfit-costly}). Surprisingly, we also show that this over-fitting is not too costly: all these algorithms still allow for constant competitive ratios (approximation of the optimum offline) under pairwise independence (\Cref{sec:overfit-not-toocostly}).

\subsection{Over-Fitting to Independence is Costly}\label{sec:overfit-costly}
Next, we show that the assumption of independence comes at a cost: while ignorant algorithms are known to be $(\sqrt{2}-1)\approx 0.414$-competitive against the optimal offline benchmark \cite{caragiannis2021relaxing,gupta2025pairwise},
many (optimal) $1/2$-competitive algorithms for the same marginals under independence suffer a PoI of at most $1/3\approx 0.333$, even against the weaker online benchmark.

\begin{restatable}{thm}{poimanyalgs}\label{thm:corr-blind-gap-many-algos}
    The PoI of the following algorithms is at most $1/3$:
    \begin{itemize}
        \item The optimal online policy for the independent setting (obtained by backward induction) \cite{krengel1978semiamarts}.
        \item The single-threshold algorithm accepting the first value $V_i\geq \frac{1}{2}\E_\bot[\max_iV_i]$ \cite{kleinberg2012matroid}.
        \item The single-threshold algorithm accepting the first value $V_i\geq \textrm{median}_\bot[\max_iV_i]$~\cite{samuel1984comparison}.

        \item The single-sample algorithm, which observes a sample $\tilde{\vec{V}}\sim \calD$ independent from $\vec{V}\sim \calD$ and accepts the first value $V_i\geq \max_i \tilde{V}_i$ \cite{rubinstein2020optimal}.
    \end{itemize}
    Moreover, there is one common pairwise-independent joint distribution witnessing this PoI for all these algorithms.
\end{restatable}

\begin{proof}[Proof (Sketch)]
    The construction is as follows. Fix $n\geq 2$ and $r<1$ with $rn\geq 1$. Consider $n+1$ items, with $V_i\sim \Ber(1/n)$ for $i=1,\dots,n$ and $V_{n+1}\sim rn\cdot \Ber(1/n)$.
    Define a joint distribution $\calD$ as follows: with probability $\frac{n+1}{2n}$, choose two items uniformly at random and make them nonzero (items $1,\dots,n$ take value $1$, item $n+1$ takes value $rn$), and with probability $\frac{n-1}{2n}$ all items are zero. This distribution has the stated marginals and is pairwise independent. (See \Cref{app:poi-independence}.)
    
    For this construction, an optimal (correlation-aware) online algorithm $\calA$ wait for the second non-zero, and hence equal to $\max_i V_i$. This allows $\calA$ to always accept $\max_i V_i$, and obtain value $\E_\calD[\max_i V_i]$, which routine calculation shows tends to $3/2$ as $r\to 1$. 
    However, all above algorithms can be shown to accept the first nonzero value (which must be one) or even accept zero(!) with probability one or tending to one. Thus, all these algorithms have expected value tending to at most $1/2$, and the bound follows. See full proof in \Cref{app:poi-independence}.
\end{proof}

\subsection{Over-Fitting to Independence is not too Costly}\label{sec:overfit-not-toocostly}

As we show in \Cref{thm:corr-blind-gap-many-algos}, over-fitting to the independent case for a suite of algorithms incurs suboptimal ratios under pairwise-independence. 
Here we show the algorithmic counterpart: these algorithms' competitive ratios are not catastrophically suboptimal.
\begin{restatable}{thm}{independencenotcostly}
    Under pairwise independence, the competitive ratio is at least
    \begin{itemize}
        \item $\frac{1}{4}\left(1-\frac{1}{e}\right)\approx 0.158$ for the optimal online policy for the independent setting.
        \item $\frac{1}{4}\left(1-\frac{1}{e}\right)\approx 0.158$ for the single-threshold algorithm accepting the first value $V_i\geq \frac{1}{2}\E_\bot[\max_iV_i]$.
        \item $1-\ln 2\approx 0.306$  for the single-threshold algorithm accepting the first $V_i\geq \textrm{median}_\bot[\max_iV_i]$.\footnote{For this, we assume continuous marginal distributions, as in \Cref{sec:new-algos}, so that ties occur with probability zero.}

        \item $3-\sqrt{5}-\ln 2 \approx 0.07$ for the single-sample algorithm, which observes a sample $\tilde{\vec{V}}\sim \calD$ independent from $\vec{V}$ and accepts the first value $V_i\geq \max_i \tilde{V}_i$ \cite{rubinstein2020optimal}, as proven by \cite{gupta2025pairwise}.\footnote{We state this algorithm's known bound due to \cite{gupta2025pairwise}, only to parallel the phrasing of \Cref{thm:corr-blind-gap-many-algos}.}
    \end{itemize}
\end{restatable}

We defer the analyses of the first two policies above to \Cref{app:poi-independence}. Here we focus on the median-based single threshold algorithm, a modification of which we show yields a $(\sqrt{2}-1)$-competitive and $\frac{1}{2}$-competitive single-threshold algorithms under adversarial- and random-order arrivals. In \Cref{app:mechanism} we outline the mechanism design implications of this algorithm.

\cref{lem:single-threshold-pi} yields the following bound for the median rule of \cite{samuel1984comparison}.
\begin{cor}
    The single-threshold algorithm accepting the first $V_i\geq \textrm{median}_\bot[\max_iV_i]$ has competitive ratio under pairwise independence of at least $1-\ln 2\approx 0.306$.
\end{cor}
\begin{proof}
    Recall that a median of a real-valued distribution $\calD$ is a value $x$ such that both 
    \begin{align*}
        \Pr_{X\sim \calD}[X\geq x] & \geq \frac{1}{2}\\
        \Pr_{X\sim \calD}[X\leq x] & \geq \frac{1}{2}.
    \end{align*}
    By union bound, we have that
    $$\frac{1}{2} \leq \Pr_\bot \left[\max_i V_i\geq \tau\right] \leq \sum_i \Pr[V_i\geq \tau]=S.$$
    On the other hand, 
    $$\frac{1}{2} \leq \Pr_\bot \left[\max_i V_i \leq \tau\right] = \prod_i (1-p_i) \leq \exp\left(-\sum_i p_i\right)=\exp(-S).$$
    Taking out logs and simplifying, we get 
    $\frac{1}{2}\leq S\leq \ln 2.$
    Plugging the above into \Cref{lem:single-threshold-pi}, we get 
    \begin{align*}
    \E_\calD[V_t] & \geq \min\left(3/8,\;1-\ln 2\right)\cdot \E_\calD[\max_i V_i] = (1-\ln 2)\cdot \E_\calD[\max_i V_i] \approx 0.306 \cdot \E_\calD[\max_i V_i]. \qedhere 
    \end{align*}
\end{proof}

\section{Summary and Open Questions}

    This work suggests a broad research direction: systematically studying the price of correlation blindness in stochastic online optimization, particularly relative to correlation-aware online benchmarks.
    We took the prototypical prophet inequalities problem as a testbed, but a number of results carry over more broadly. Beyond further exploring the generality of the phenomena discovered, we point out other directions suggested by our work.

    \Cref{thm:blind-aware-prophet} shows that correlation blindness incurs no loss in competitive ratio. However, it only proves \emph{existence} of optimally-competitive correlation-blind algorithms. Can it be made constructive, by transforming correlation-aware guarantees into explicit correlation-blind algorithms?

    In contrast, \Cref{thm:meta-poi} proves that $PoI \leq CR$ (the competitive ratio).
    We have used this inequality (which we show is an equality for prophet inequalities) to upper bound the price of ignorance, by improving the competitive ratio upper bounds. 
    Can the above inequality be used to prove competitive ratio lower bounds by improving PoI lower bounds directly?

    Finally, in \Cref{thm:improved-threshold-algo,thm:competitive-ratio-gap} we ruled out the optimality of both previous upper and lower bounds for pairwise-independent prophet inequalities, and  significantly narrowed the gap between these, from $[0.414, 0.5]$ to $[\crlb,\crub]$. 
    We are aware of minor improvements for both bounds, though these are significantly more calculation-heavy, and do not contribute any additional insight into the problem. 
    Can one close the remaining gap?

\paragraph{AI Disclosure.} Some of our results were obtained by interacting with ChatGPT 5.6 and~6~Pro. 
The Model found the upper bound example separating pairwise- from fully-independent prophet inequalities (\Cref{thm:competitive-ratio-gap}); its search was helped by an LP capturing the optimal correlation-blind online algorithm, which the authors provided. 
The Model also found the algorithm improving our (now warm-up) threshold-based algorithm (\Cref{thm:improved-threshold-algo}), following a prompt to search for tight examples for all three known $(\sqrt{2}-1)$-competitive algorithms (ours and those of \cite{caragiannis2021relaxing,gupta2025pairwise}); the Model found that each algorithm’s tight example admits a better algorithm, and generalized the threshold rule to get better bounds for all inputs. 
Finally, the Model also suggested that the competitive ratios of blind and aware algorithms are the same, and that this should be provable using a minimax argument, similarly to the proof of \Cref{thm:blind-aware-prophet}. Formalizing this by proving that for competitive ratios we can focus on finitely many distributions and algorithms, as we do in \Cref{sec:prophet-equivalence}, is due to the (human) authors. Said authors proved all other results and wrote all results in this work---with some copy-editing and \LaTeX{} assistance from the Model and Google Deep Review---and are responsible for all contents of this paper.

\appendix
\section*{APPENDIX}
\crefalias{section}{appendix}
\crefalias{subsection}{appendix}
\section{Prior Work: OCRS}\label{sec:OCRS}

As stated above, all previous algorithms for Pairwise-independent prophet inequalities are ignorant of the joint distribution \cite{caragiannis2021relaxing,gupta2025pairwise}.
The only algorithms whose \emph{presentation} seems to indicate that they require knowledge of the full joint distribution are the state-of-the-art $(\sqrt{2}-1)$-competitive algorithms of \cite{caragiannis2021relaxing,gupta2025pairwise}, which seem to require $p_i = \Pr[V_i = \arg\max_j V_j]$ (with some tie-breaking as appropriate). However, as we show, both can be modified, via standard approaches.

Both algorithms are essentially Online Contention Resolution Schemes (OCRS) \cite{feldman2016online}, and are used to round a solution of the following program:
\begin{align*}
    \max_{\vec{x}\in \Delta_n} \sum_{i=1}^n x_i \cdot \E[V_i \mid V_i \textrm{ is in its top $x_i$ percentile}].
\end{align*}
As shown by \cite{feldman2016online}, this program: (1) upper bounds the expected optimum $\E[\max_i V_i]$, even if we take $\vec{x}=\vec{p}$ (regardless of correlation, which this relaxation explicitly ignores), (2) is convex, and hence solvable in polynomial time. The approach advocated by \cite{feldman2016online} to use this program and OCRS to obtain prophet inequalities is simple: compute thresholds (and random tie-breaking) such that $V_i$ is \emph{active} with probability $x_i$, precisely when $V_i$ is in its top $x_i$ percentile.
Then, using an OCRS which guarantees that $\Pr[i \textrm{ selected} \mid i \textrm{ active}]\geq \alpha$ yields by linearity of expectation a value at least $\alpha$ times the above program, and hence at least $\alpha\cdot \E[\max_i V_i]$.

Now, while both algorithms of \cite{caragiannis2021relaxing,gupta2025pairwise} round the solution $\vec{x}=\vec{p}$, which is a feasible solution to this program, one can simply solve the program (which note requires only knowledge of the marginal distributions $F_i$), and run those papers' OCRS on top of this solution, to obtain an $\alpha=(\sqrt{2}-1)$-competitive solution.
We conclude that the state-of-the-art bound for pairwise-independent prophet inequalities are achievable using correlation-blind algorithms.
\section{Deferred Proofs of \Cref{sec:prelims}}\label{app:prelims}

In this section we prove, for completeness, some simple and standard facts about $k$-wise independence, and the $k$-wise independence of the distributions presented in \Cref{sec:prelims}. 

\closure*
\begin{proof}
    Item~\ref{prop:k->k-1} follows because every collection of at most
    $k-1$ coordinates is also a collection of at most $k$ coordinates.

    For Item~\ref{prop:k-times-constants}, let $I$ be any set of at most
    $k$ indices, and let $A_i\subseteq\mathbb R$ be Borel sets for
    $i\in I$. Since the $X_i$, $i\in I$, are mutually independent,
    \begin{align*}
        \Pr\left[\bigcap_{i\in I}\{f_i(X_i)\in A_i\}\right]
        &=\Pr\left[\bigcap_{i\in I}
            \{X_i\in f_i^{-1}(A_i)\}\right]\\
        &=\prod_{i\in I}\Pr[X_i\in f_i^{-1}(A_i)]\\
        &=\prod_{i\in I}\Pr[f_i(X_i)\in A_i].
    \end{align*}
    Thus the transformed vector is $k$-wise independent.

    For Item~\ref{prop:k-products}, take any set of at most $k$
    coordinates from the concatenated vector, and split it into
    coordinates indexed by $I$ from $\vec X$ and by $J$ from $\vec Y$.
    Since both vectors are $k$-wise independent, the selected coordinates
    within each vector are mutually independent. Since $\vec X$ and
    $\vec Y$ are independent of each other, the two selected groups are
    also independent of each other. Hence all selected coordinates are
    mutually independent, so the concatenated vector is $k$-wise
    independent.
\end{proof}

\convex*
\begin{proof}
    For any $r\leq k$, distinct coordinates $j_1,\ldots,j_r$ and measurable sets $A_1,\ldots,A_r$:
\begin{align*} \Pr_{\calD}\left[\bigcap_{\ell=1}^r\{X_{j_\ell}\in A_\ell\}\right] 
&=\sum_{i}\lambda_i \Pr_{\calD^{(i)}}\left[\bigcap_{\ell=1}^r\{X_{j_\ell}\in A_\ell\}\right]\\ 
&=\sum_{i}\lambda_i \prod_{\ell=1}^r\Pr_{\calD^{(i)}}[X_{j_\ell}\in A_\ell] \\ 
&=\sum_{i}\lambda_i \prod_{\ell=1}^r\Pr_{\calD}[X_{j_\ell}\in A_\ell]\\ &=\prod_{\ell=1}^r\Pr_{\calD}[X_{j_\ell}\in A_\ell]. \qedhere \end{align*}
\end{proof}

\begin{fact}\label{fact:binarypairwise}
    A random binary vector $\vec{X}\in \{0,1\}^n$ is pairwise independent iff $\Pr[X_i=X_j=1]=\Pr[X_i=1]\cdot \Pr[X_j=1]$ for all $i\neq j\in [n]$. 
\end{fact}
\begin{proof}
    Pairwise independence implies the claimed condition, which is only one of the four identities needed for pairwise independence, $\Pr[X_i=a,X_j=b]=\Pr[X_i=a]\cdot \Pr[X_j=b]$ for $a,b\in \{0,1\}$. To prove that it is sufficient, we note that it implies all three other identities, using for example that $$\Pr[X_i=1,X_j=0]=\Pr[X_i=1]-\Pr[X_i=X_j=1] = \Pr[X_i=1] - \Pr[X_i=1]\cdot \Pr[X_j=1].$$ 
    For example, this gives
    \begin{align*}
    \Pr[X_i=1,X_j=0] & = \Pr[X_i=1]\cdot (1-\Pr[X_j=1]) = \Pr[X_i=1]\cdot \Pr[X_j=0]\\
    \Pr[X_i=0,X_j=1] & = (1-\Pr[X_i=1])\cdot \Pr[X_j=1] = \Pr[X_i=0]\cdot \Pr[X_j=1],
    \end{align*}
    which then similarly implies 
    \begin{align*}
    \Pr[X_i=0,X_j=0] & = \Pr[X_i=0]\cdot (1-\Pr[X_j=1]) = \Pr[X_i=0]\cdot \Pr[X_j=0]. \qedhere 
    \end{align*}
\end{proof}

\Tsubsets*
\begin{proof}
    By symmetry and linearity of expectation, since $T=\sum_i X_i$, we have $\Pr[X_i=1]=\E[T]/n$.
    On the other hand, ${T\choose 2}=\sum_{i\neq j}\mathds{1}[X_i=X_j=1]$. Therefore, by symmetry and linearity of expectation, $\E[{T \choose 2}/{n\choose 2}]=\Pr[X_i=X_j=1]$. Combining both facts and \Cref{fact:binarypairwise}, we find that pairwise independence is satisfied iff $\E[{T \choose 2}/{n\choose 2}] = (\E[T]/n)^2$.
\end{proof}

Next we turn to proving \Cref{lem:k-wise-distribution}. 
\kwisedistribution*

\begin{proof}
That $X_n \sim \mu$ is immediate from the construction. Moreover,
since
\[
X_n = \sum_{i=1}^{n-1} X_i \pmod m,
\]
the variable $X_n$ is determined by $X_1,\dots,X_{n-1}$.

It remains to prove $k$-wise independence. It suffices to consider sets
$S \subseteq [n]$ with $|S| = k = n-2$, since independence of smaller
subcollections follows by marginalizing (\Cref{fact:closure-props}). We show that $\vec{X}_S \triangleq
(X_i)_{i\in S}$ has the product distribution.
If $n-1 \notin S$, this is immediate: $X_S$ is a subcollection of the
mutually independent variables $X_1,\dots,X_{n-2},X_n$.

Now suppose that $n-1 \in S$. Since $|S| = n-2$, there exists some
$j \in [n-2]\setminus S$. We claim that, even after conditioning on the
coordinates $\{X_i : i \in S\setminus\{n-1\}\}$, the coordinate $X_{n-1}$
is uniform on $\mathbb{Z}_m$.
To see this, first reveal all variables except $X_{n-1}$ and $X_j$; that is,
reveal $X_n$ and all $X_i$ with $i \in [n-2]\setminus\{j\}$. This fixes the
quantity
\[
C
\triangleq
X_n - \sum_{i\in [n-2]\setminus\{j\}} X_i
\pmod m.
\]
Under this (almost) full conditioning,
\[
X_{n-1} = C - X_j \pmod m.
\]
Since $X_j$ is still uniform on $\mathbb{Z}_m$ conditioned on all realized values of $\{X_i \mid i\in [n-2]\setminus \{j\}\}$ (of which it is independent), it follows that, for every $c \in \mathbb{Z}_m$,
\[
\Pr[X_{n-1}=c \mid X_n,\{X_i : i\in [n-2]\setminus\{j\}\}]
=
\Pr[X_j = C-c \mid X_n,\{X_i : i\in [n-2]\setminus\{j\}\}]
=
\frac{1}{m}.
\]
Now average this identity over all values of the revealed variables that are
not among the conditioned coordinates $\{X_i : i \in S\setminus\{n-1\}\}$.
By the law of total probability, for every assignment
$\{X_i=x_i : i\in S\setminus\{n-1\}\}$ and every $c\in\mathbb{Z}_m$,
\[
\Pr\!\left[
X_{n-1}=c
\,\middle|\,
X_i=x_i \text{ for all } i\in S\setminus\{n-1\}
\right]
=
\frac{1}{m}.
\]
Thus $X_{n-1}$ is uniform and independent of the coordinates
$\{X_i : i\in S\setminus\{n-1\}\}$. Since these latter coordinates are
themselves a subcollection of the mutually independent variables
$X_1,\dots,X_{n-2},X_n$, the coordinates in $S$ have the product distribution.
Therefore every $k$-subcollection is independent, and hence
$X_1,\dots,X_n$ are $k$-wise independent.
\end{proof}

Finally, we prove the stated properties of total variation distance which we need.
   \TVbdd*
    \begin{proof}
    This follows by triangle inequality, as follows:
    \begin{align*}
    \left|\mathbb{E}_{X\sim P}[f]-\mathbb{E}_{Y\sim Q}[f]\right|
    &=
    \left|\sum_{\omega\in\Omega} f(\omega)\bigl(P(\omega)-Q(\omega)\bigr)\right| \\
    &\le
    \sum_{\omega\in\Omega} |f(\omega)|\, |P(\omega)-Q(\omega)| \\
    &\le
    \|f\|_\infty \sum_{\omega\in\Omega} |P(\omega)-Q(\omega)| \\
    &=
    2\|f\|_\infty d_{\mathrm{TV}}(P,Q). \qedhere 
\end{align*}
\end{proof}

\section{Deferred Proofs of \Cref{sec:correlation-blindness-cost}}\label{app:simple-11/2}\label{app:meta}

In this section, we provide proofs deferred from \Cref{sec:correlation-blindness-cost}, restated below for ease of reference.

\subsection{The Prophet Benchmark: Equivalence}

\disretization*
\begin{proof}
    By \Cref{lem:finite-support-rounding-function}, there exists a deterministic mapping $f:\mathbb{R}\to\mathbb{R}$ with finite support, $|Im(f)|<\infty$, satisfying $f(x)\leq x$, and for any $\calD\in \kI$:
    $$\E_{\vec{V}\sim\calD}[\max_i f(V_i)]\geq (1-\eps)\cdot \E_{\vec{V}\sim\calD}[\max_i V_i].$$
    For any $\mathcal{D}\in \kI$, let $\mathcal{D}'=f(\mathcal{D})$ denote the
    joint distribution obtained by applying $f$ coordinatewise to a vector
    drawn from $\mathcal{D}$. 
    Since $f$ is deterministic, $\calD'\in \kI$ (\Cref{fact:closure-props}).
    
    Let $\calA'$ be a correlation-blind algorithm with competitive ratio $\beta$ on $\calD'\in \kI$. Then we define an algorithm $\calA$ which on joint distribution $\calD\in \kI$ applies the mapping $f$ to each $\calD_i$ and runs $\calA'$ on the obtained input. This algorithm $\calA$ achieves value at least
    \begin{align*}\E_{\vec{V}\sim \calD} [val(\calA,\vec{V})] & \geq \E_{\vec{V}\sim \calD} [val(\calA',f(\vec{V}))] & x\geq f(x)\\
    & \geq \beta\cdot \E_{\vec{V}\sim \calD} [\max_i f(V_i)] & \textrm{$\calA'$ is $\beta$-competitive on $\calD'=f(\calD)$} \\
    & \geq \beta (1-\eps) \cdot \E_{\vec{V}\sim \calD} [\max_i V_i]. & \textrm{last property of $f$} & \qedhere 
    \end{align*}
\end{proof}

\begin{lem}\label{lem:finite-support-rounding-function}
Fix $\eps>0$. For any marginals $\calD_1,\dots,\calD_n$
with finite expectations,  there exists a
deterministic mapping $f:\mathbb{R}\to\mathbb{R}$ with $|Im(f)|<\infty$ satisfying $f(x)\leq x$ and for any $\calD\in \kI$ with these marginals:
\[
\mathbb{E}_{\vec V\sim\mathcal D}\left[\max_i f(V_i)\right]
\geq (1-\eps)\,
\mathbb{E}_{\vec V\sim\mathcal D}\left[\max_i V_i\right].
\]
\end{lem}

\begin{proof}
    For $\delta=\eps/3$ and $\tau<\infty$ chosen below, we take $f$ to be:
    $$f(x) =\begin{cases}
        0 & x \leq \delta \max_i \E[V_i] \\
        (1+\delta)^{\lfloor\log_{1+\delta} \min(x,\tau)\rfloor} & \textrm{else}.
    \end{cases}$$
    By definition, $f(x)\leq x$ for all $x\geq 0$. 
    We further prove finiteness of $|Im(f)|$:
    Let $M:=\max_i \E[V_i]$. Then, we have that $Im(f)\subseteq \{0\}\cup [\delta M/(1+\delta),\tau]$. 
    Since $f$'s image only takes on values which are powers of $(1+\delta)$ (or $0$), we have that  $|Im(f)| \leq 2+\log_{1+\delta}(\tau/(\delta M)) \leq 2+O(\delta^{-1} \tau/(\delta M)) < \infty$.
    We turn to proving $f$'s remaining property.

    Since $\mathbb{E}[V_i]<\infty$, dominated convergence gives
    $\sum_i\mathbb{E}[(V_i-\tau)_+]\to 0$ as $\tau\to\infty$. Choose a finite
    $\tau$ such that this sum is at most $\delta M$. Pointwise, i.e., for any realization of $\vec{V}$,
    \[
    \max_i V_i-\max_i\min(V_i,\tau)
    \leq \sum_i(V_i-\tau)_+.
    \]
    Therefore, for every $\mathcal{D}\in \kI$, since $\mathbb{E}_{\mathcal{D}}[\max_i V_i]\geq M$,
    \[
    \mathbb{E}_{\mathcal{D}}[\max_i\min(V_i,\tau)]
    \geq \mathbb{E}_{\mathcal{D}}[\max_i V_i]-\delta M
    \geq (1-\delta)\mathbb{E}_{\mathcal{D}}[\max_i V_i].
    \]
    
    If $\max_i\min(V_i,\tau)>\delta M$, a coordinate attaining this maximum
    is not zeroed out, and rounding it down to a power of $(1+\delta)$ gives
    \[
    \max_i f(V_i)>
    \frac{\max_i\min(V_i,\tau)}{1+\delta}
    \geq (1-\delta)\max_i\min(V_i,\tau).
    \]
    Otherwise, $(1-\delta)\max_i\min(V_i,\tau)-\delta M\leq 0$, while
    $\max_i f(V_i)\geq 0$. Thus, in either case,
    \[
    \max_i f(V_i)\geq
    (1-\delta)\max_i\min(V_i,\tau)-\delta M.
    \]
    Taking expectations and combining this with the bound above yields
    \[
    \mathbb{E}_{\mathcal{D}}[\max_i f(V_i)]
    \geq (1-\delta)^2\mathbb{E}_{\mathcal{D}}[\max_i V_i] - \delta M
    \geq (1-3\delta)\mathbb{E}_{\mathcal{D}}[\max_i V_i] = (1-\eps)\mathbb{E}_{\mathcal{D}}[\max_i V_i]. \qedhere 
    \]
\end{proof}

\finite*
\begin{proof}
    Let $S_i=\operatorname{supp}(\mathcal{D}_i)$ and
    $\mathcal{R}=S_1\times\cdots\times S_n$. Represent a joint distribution
    $\mathcal{D}$ by the vector $(p_{\vec r})_{\vec r\in\mathcal{R}}$, where
    $p_{\vec r}=\Pr_{\mathcal{D}}[\vec V=\vec r]$. The conditions $ p_{\vec r}\geq 0,\sum_{\vec r\in\mathcal{R}}p_{\vec r}=1,$
    together with the marginal and $k$-wise-independence constraints, are
    finitely many linear equalities of the form
    $$\sum_{\vec{r}\in R: \bigwedge_{i\in I} (r_i = x_i)} p(\vec{r}) = \prod_{i\in I} \Pr_{V_i\sim \calD_i}[V_i = x_i]$$
    for some set $I\subseteq [n]$ of size $|I|\leq k$ and values $x_i\in support(\calD_i)$.
    Thus, $\kI(\mathcal{D}_1,\dots,\mathcal{D}_n)$ is a bounded polyhedron, hence a
    polytope. A polytope described by finitely many constraints has finitely
    many vertices, and every point in it is a convex combination of its
    vertices. Therefore, every $\mathcal{D}\in \kI(\mathcal{D}_1,\dots,\mathcal{D}_n)$
    is a convex combination of a finite set of joint distributions.
    
    There are also finitely many possible histories at which an online
    algorithm makes a decision, since each value belongs to a finite support
    and there are $n$ steps. Let $H<\infty $ be the number of such histories. A
    deterministic algorithm assigns either accept or reject to each history,
    so there are at most $2^H$ deterministic algorithms. Fixing the internal
    randomness of any randomized algorithm determines one such deterministic
    algorithm. Hence every randomized algorithm is a convex combination over this finite set of deterministic
    algorithms.
\end{proof}

\subsection{The Online Benchmark: Divergence}\label{app:poi}

Next, we turn to proving price of ignorance bounds, starting with the following.

\poiinterface*
\begin{proof}
    By Property \ref{prop:1/2fixed} an optimal (correlation-aware) online algorithm $\calA$ knows the world, and hence whether $\max_i V_i = V_n$ by time $n-2$, and so  may always select $\max_i V_i$ and therefore the best such aware algorithm $\calA$ attains value $\E_w[val(\calA,\vec{V})]=\E_w[\max_i V_i] = 2-\eps$. 
    Next, fix a correlation-blind algorithm $\calB$. Let $\calG$ be the good event guaranteed by Property \ref{prop:1/2random}.
    Since $V_1,\dots,V_{n-2}\leq 1$ and $V_{n-1}=1$ always, algorithm $\calB$ may safely observe and reject $V_1,\dots,V_{n-2}$.
    Upper bounding $\calB$'s gain when $\calG$ does not occur
    by $\frac{1}{\eps}$ (a trivial upper bound on $\max_i V_i$), we have by total expectation that:
    \begin{align*}
        \min_\calD \E_\calD[val(\calB,\vec{V})] & \leq 
        \E_{\calD\sim \Uni(\calF)} \E_\calD[val(\calB,\vec{V})] \\
        & \leq \E_{\calD\sim \Uni(\calF)} \E_\calD[val(\calB,\vec{V}) \mid \calG] \cdot \Pr[\calG] + \frac{1}{\eps}\cdot \eps^2 \\
        & \leq 1+2\eps.
    \end{align*}
    Therefore, the PoI of $k$-wise-independent prophet inequalities is at most $\frac{1+2\eps}{2-\eps}\leq 1/2+3\eps$.
\end{proof}

Now we prove a simple price of ignorance of $1/2$ w.r.t.~the optimal online algorithm under pairwise independence.
That is, we prove the following.
\poihalf*
We recall our construction used for this proof.
\halfexample*
\begin{proof}[Proof of \Cref{thm:poi-on-pi-pi}]
    First, we note that a distribution $\calD$ as desired exists, e.g., letting $T=2\cdot \Ber({r\choose 2}/(r-1)^2) = 2\cdot \Ber(\frac{r}{2(r-1)})$, which gives $\Pr_{\vec{X}\sim \calD}[X_i\neq 0] = \E[T]/r = \frac{1}{r-1}$. Taking $r=\frac{1}{\eps}+1$, this also gives the desired marginals.
    By the parity of the number of ones ($T\in \{0,2\}$) in any $\vec{X}\sim \calD$, the variables $V_1,\dots,V_{n-2}$, which include the first $r-1$ values of $\vec{X}\sim \calD$, determine $V_n$. That is, this construction satisfies Property \ref{prop:1/2fixed}.
    Next, to verify Property \ref{prop:1/2random}, we specify what we mean by \emph{many} independent copies of $\calD$. We let this number of copies be $C=\left\lceil\frac{6}{\eps^3}\ln\frac1\eps\right\rceil$. For each copy $\vec{X}^{(c)}\sim \calD$ (with $c\in [C]$), let $ I_c:=\mathds{1}\left[\sum_{j=1}^{r-1}X_j^{(c)}\text{ is odd}\right].
$
Since each realization of $\calD$ has an even number of nonzeros,
$I_c=X_r^{(c)}$. Thus the indicators $I_1,\dots,I_C$ are i.i.d.\
$\Ber(\eps)$. Let
\[
    Z:=\sum_{c=1}^C I_c\sim\mathrm{Bin}(C,\eps),
    \qquad
    \mu:=\mathbb{E}[Z]=\eps C,
\]
and define
\[
    \calG:=\{Z\le(1+\eps)\mu\}.
\]
The event $\calG$ is determined by the revealed variables. By the
Chernoff bound,
\[
    \Pr[\neg\calG]
    =\Pr[Z>(1+\eps)\mu]
    \le\exp\left(-\frac{\mu\eps^2}{3}\right)
    =\exp\left(-\frac{\eps^3C}{3}\right)
    \le\eps^2.
\]
On $\calG$, averaging over the uniformly chosen designated copy gives
\[
    \mathbb{E}_{\mathcal D\sim\Uni(\calF)}
    \left[
        \mathbb{E}_{\mathcal D}
        [V_n\mid V_1,\dots,V_{n-2}]
    \right]
    =\frac1C\sum_{c_*=1}^C\frac{I_{c_*}}{\varepsilon}=\frac{Z}{C\eps}
    \le1+\eps.
\]
Thus by \Cref{lem:poi-interfacte} the PoI is at most $1/2+3\eps$. Taking $\eps\to 0$, the theorem follows.
\end{proof}

Replacing the ($C=\lceil \frac{6}{\eps^3}\ln \frac{1}{\eps}\rceil$ many copies of the) pairwise-independent distribution in the above proof by the $k$-wise independent distribution of \Cref{lem:k-wise-distribution}, we obtain the following:

\begin{thm}
     The PoI of $k$-wise independent prophet inequalities w.r.t.~the optimal online algorithm is at most $1/2+\eps$ for instances with $n=\Omega\left(\frac{k}{\eps^3}\log(\frac{1}{\eps})\right)$ many variables $V_1,\dots,V_n$.
\end{thm}

Put otherwise, the $n$-wise independence sufficient to compute the optimal online policy is asymptotically optimal: allowing for any $(1/2+\Omega(1))$-approximation  of the optimal online policy requires $\Omega(\poly(\eps)\cdot n)$-wise independence. 
In the next example we refine this $\Omega(\poly(\eps) n)$ lower bound and show that even $(n-O(\poly(\frac{1}{\eps})))$-wise independence is necessary for a $(1/2+\Omega(\eps))$ PoI.

\optontighter*

\begin{proof}[Proof of \Cref{thm:k-wise-opton-tighter}]
    Our distribution is constructed as follows. 
    First, take the $k$-wise independent distribution on $k+2$ variables in $\mathbb{Z}_m$, for $m=\lceil \frac{1}{\eps}\rceil$, as in \Cref{lem:k-wise-distribution}, $X_1,\dots,X_{k+2}$, where $X_{k+2}\sim \Uni(\mathbb{Z}_m)$.
    Let $Y_i\sim \Uni(\mathbb{Z}_m)/m$ for $i=1,\dots,r$ be independent of each other and of $\vec{X}$,  for $r=\lceil \frac{6\log(1/\eps)}{\eps^3}\rceil$, and let $Y_{r+1}=X_{k+1}/m$. (Note that $Y_{r+1} \sim\Uni(\mathbb{Z}_m)/m$.)
    The different worlds are given by a permutation $\sigma$ over $[r+1]$.
    The value vector $\vec{V}$ is as follows:
    \begin{align*}
        V_i = \begin{cases}
            X_i/m & i \leq k \\
            Y_{\sigma(i-k)} & i\in [k+1,k+r+1] \\
            1 & i = k+r+2 \\
            \frac{1}{\eps}\cdot \mathds{1}[X_{k+2}=1] & i = k+r+3.
        \end{cases}
    \end{align*}
    Note that each such world has $n=k+r+3$ variables that are $k$-wise independent, which, since $r=\Omega\big(\frac{\log(1/\eps)}{\eps^3}\big)$, means these distributions are $\big(n-\Omega\big(\frac{\log(1/\eps)}{\eps^3}\big)\big)$-wise independent.
    
    We turn to proving that this construction satisfies the conditions of \Cref{lem:poi-interfacte}.
    Property~\ref{prop:1/2fixed} holds by \Cref{lem:k-wise-distribution}, since $V_1,\dots,V_{n-2}$ contain $X_1/m,\dots,X_{k+1}/m$, which determine~$V_n$.
    For Property \ref{prop:1/2random}, as in the proof of \Cref{thm:poi-on-pi-pi}, the same Chernoff bound shows that for $I_i := \mathds{1}[m(V_i + \sum_{j\leq k}V_j) = 1 \mod m]$, we have that
    $Z:=\sum_{i=k+1}^{r+k+1} I_i \sim\mathrm{Bin}(r+1,\eps)$ 
    satisfies $\E[Z]=\eps(r+1)$ and therefore $\Pr[Z \leq \eps(1+\eps)(r+1)] \geq 1-\eps^2$.
    Let $\calG=\{Z \leq \eps(1+\eps)(r+1)\}$. 
    When $\calG$ occurs, averaging over the uniformly-random choice of designated copy, and using that $V_n\neq 0 \iff I_{k+\sigma^{-1}(r+1)}=1$:
    \[
    \mathbb{E}_{\mathcal D\sim\Uni(\calF)}
    \left[
        \mathbb{E}_{\mathcal D}
        [V_n\mid V_1,\dots,V_{n-2}]
    \right]
    =\frac1{r+1}\sum_{i=k+1}^{k+r+1}I_i \cdot \frac{1}{\varepsilon}=\frac{Z}{(r+1)\eps}
    \leq 1+\eps.
    \]
    Thus, by \Cref{lem:poi-interfacte} the PoI is at most $1/2+3\eps$. Reparameterizing $\eps\mapsto \eps/3$, the theorem follows.
\end{proof}

Next, we extend our meta-theorem of \Cref{thm:meta-poi} to random order arrivals. Intuitively, we would like to repeat the same pattern, with the variables of a hard (witness) input preceded by numerous variables of effectively no value, which (1) determine the non-null variables, helping the correlation-aware algorithm, and (2) have so many copies drawn from the same distribution that the correlation-blind algorithm effectively learns nothing about these valuable variables.

Unfortunately, under random order, this cannot be guaranteed directly, since the signalling variables may arrive too late. To overcome this, we provide a construction where each of the $C$ copies of \Cref{lem:k-wise-distribution} used in \Cref{thm:meta-poi} has a large number of mutually pairwise-independent copies which nonetheless all determine the same variable. The abstraction is as follows.

\begin{lem}\label{lem:copied-k-wise-distribution}
    Fix a random variable $Z\in \mathbb{Z}_m$, and for $i=1,\dots,K$, let 
    \begin{align*}
        & X^{(i)}_1,X^{(i)}_2 \overset{iid}{\sim} \mathrm{Uni}(\mathbb{Z}_m), \quad \textrm{independently  across $i$ and independent of $Z$}\\
        & X^{(i)}_3 \triangleq Z - (X^{(i)}_1+X^{(i)}_2) \;\mathrm{ mod\; }m.
    \end{align*}
    Then, $Z,X^{(1)}_1,X^{(1)}_2, X^{(1)}_3,\dots,X^{(K)}_1,X^{(K)}_2, X^{(K)}_3$ are pairwise independent and $Z$ is determined by $X^{(i)}_1,X^{(i)}_2, X^{(i)}_3$ for any $i\in [K]$.
\end{lem}
\begin{proof}
    For any $i$, the variables $X^{(i)}_1,X^{(i)}_2, X^{(i)}_3, X^{(i)}_4 = Z$ are a copy of the distribution of \Cref{lem:k-wise-distribution}, and therefore $Z$ is indeed determined by $X^{(i)}_1,X^{(i)}_2, X^{(i)}_3$, and moreover $X^{(i)}_1,X^{(i)}_2, X^{(i)}_3, X^{(i)}_4 = Z$ are pairwise independent for any $i$. 
    It remains only to consider variables belonging to distinct copies
    $i \neq j$. Any $X_a^{(i)}$, for $a \in \{1,2\}$, is independent of
    every variable in copy $j$, since it is independent of
    $Z,X_1^{(j)},X_2^{(j)}$. Finally, conditional on $Z$, the variables
$X_3^{(i)}$ and $X_3^{(j)}$ are independent and uniform on
$\mathbb{Z}_m$, as they use independent uniform masks. Hence, for every
$x,y \in \mathbb{Z}_m$,
\[
\Pr\left[X_3^{(i)}=x, X_3^{(j)}=y\right]
= \frac{1}{m^2}
= \Pr\left[X_3^{(i)}=x\right]
  \Pr\left[X_3^{(j)}=y\right].
\]
Thus every pair of variables in the entire collection is independent.
\end{proof}

The use of multiple triples of variables determining each non-null variable is motivated by the following simple lemma. It asserts the intuitive claim that if we take sufficiently many triples, then each non-null variable is determined by some triple revealed before any non-null variables arrive.

\begin{lemma}[Balls and squares] \label{lem:balls-and-squares} 
There are $C$ colors, with $K$ disjoint triples of balls of each color, and $n$ squares, with objects arriving in uniformly random order. 
Let $\mathcal G$ be the event that at least one
complete triple of every color arrives before any square. If
$K = \omega(n^3 \log C)$ and $C=\omega(1)$,
then $\Pr[\mathcal G]=1-o(1)$.
\end{lemma}

\begin{proof}
Assign every object an iid arrival time distributed 
$\textrm{Uni}[0,1]$, and let
$t^\star \triangleq \left(\frac{10\log C}{K}\right)^{1/3}.$
For each color, the probability that none of its $K$ triples arrives completely
by time $t^\star$ is at most
\[
\left(1-(t^\star)^3\right)^K
\le e^{-K(t^\star)^3}
=C^{-10} = o(1).
\]
Thus, with probability at least $1-C^{-9}$, every color has a complete triple
by time $t^\star$. Moreover, the probability that some square arrives before
$t^\star$ is at most
\[
nt^\star
=
\left(\frac{10n^3\log C}{K}\right)^{1/3}
=o(1).
\]
A union bound now gives $\Pr[\mathcal G]=1-o(1)$.
\end{proof}

\metaro*

\begin{proof}[Proof (Sketch)]
    We sample $C$ vectors $\vec{Y}^{(1)},\dots,\vec{Y}^{(C)}\overset{iid}{\sim} \calD$ as in \Cref{thm:meta-poi}, with one of these used to determine the non-null variables.
    However, instead of having a single triple as in \Cref{lem:k-wise-distribution} per value $Z=enc(\vec{Y}^{(c)})$, we create $K$ triples per such vector, as in \Cref{lem:copied-k-wise-distribution}. 
    This can be shown to be pairwise independent, similarly to the construction in \Cref{thm:meta-poi}, by replacing  in the proof of pairwise independence all occurrences of  \Cref{lem:k-wise-distribution} with \Cref{lem:copied-k-wise-distribution}.
    By the latter lemma, any one of these triples of variables determines $Z$, and hence $\vec{Y}^{(c)}$.
    On the other hand, if we take $K$ sufficiently large, then by \Cref{lem:balls-and-squares}, w.h.p., for each $\vec{Y}^{(c)}$, one of the $K$ triples determining $\vec{Y}^{(c)}$ precedes all variables $(V_{3CK+1},\dots,V_{3CK+n})=\vec{Y}^{(c^*)}$ (for some $c^*$). This allows the optimal correlation-aware algorithm $\calA$, which knows $c^*$, to obtain value $OPT(\vec{V})$ w.h.p.~over the random order $\sigma$, and hence achieve an expected value 
    $\E_\sigma \E_\calD[val(\calA,\vec{V})]\geq (1-o(1))\cdot  \E_\calD[OPT(\vec{V})]$. In contrast, w.h.p.~the correlation-blind algorithm $\calB$ is faced with the same difficulty as in \Cref{thm:meta-poi}, whereby the empirical distribution $\widehat{\calD}$ of $\vec{Y}^{(1)},\dots,\vec{Y}^{(C)}$ is close to $\calD$ in expected TVD, and so the algorithm's expected value is at most what it gains for the pairwise-independent and random-order instance of $\Pi$, plus some vanishing $o(1)$ term. The theorem follows.
\end{proof}
\section{Deferred Proofs of \Cref{sec:new-algos}}\label{app:algo}

In this section, we provide proofs deferred from \Cref{sec:new-algos}.

Recall that throughout Section~\ref{sec:new-algos}, the marginals
$\calD_1,\dots,\calD_n$ are continuous. For a threshold $\tau$, write
$p_i:=\Pr[V_i\geq\tau]$ and $S:=\sum_i p_i$. Since
$\tau\mapsto\sum_i\Pr[V_i\geq\tau]$ is continuous, for every
$S\in[0,1]$ there exists $\tau\geq0$ such that $\sum_i p_i=S$.

\algexcess*
\begin{proof}
Fix an arrival order $\sigma$. 
Let $E_{i}:=\{V_i\geq \tau\}$. 
The algorithm accepts $V_i$ iff $E_i\wedge\bigwedge_{j<i} \overline{E_j}$ holds.
These events are disjoint, and $(V_i-\tau)^+$ and $E_j$ for $i\neq j$ are pairwise independent, by \Cref{fact:closure-props}. Therefore:
\begin{align*}
\E_{\calD} \left[(V_t-\tau)^+\right] & = \sum_i \E_{\calD} \left[ (V_i-\tau)^+ \cdot \mathds{1}\left[\bigwedge_{j<i} \overline{E_j}\right]\right] \\
& \geq \sum_i \E_{\calD} \left[(V_i-\tau)^+ \cdot \left(1-\sum_{j<i} \mathds{1}\left[{E_j}\right]\right)\right] & \textrm{union bound} \\
& = \sum_i \E_{\calD} \left[(V_i-\tau)^+\right] \cdot \left(1-\sum_{j<i} \Pr_\calD \left[E_j\right]\right) & \textrm{linearity + pairwise independence}\\
& = \sum_i \E_\calD\left[(V_i-\tau)^+\right]\cdot \left(1-\sum_{j<i}p_j\right).
\end{align*}

The adversarial bound follows directly, as $\sum_{j<i} p_j\leq \sum_{j\neq i}p_j \leq S$. The random-order bound follows by total expectation over the uniformly random order $\sigma$ (which is independent of $\vec{V}\sim \calD$), using that $\E_\sigma[\sum_{j<i} p_j] = \frac{1}{2}\sum_{j\neq i} p_j \leq \frac{1}{2} S$.
To strengthen the adversarial to hold against the almighty adversary, we replace the first equality above with the (looser) inequality obtained by only considering cases where a single $V_i\geq \tau$ event occurs:
$$\E_{\calD} \left[(V_t-\tau)^+\right] \geq \sum_i \E_{\calD} \left[ (V_i-\tau)^+ \cdot \mathds{1}\left[\bigwedge_{j\mathbf{\neq} i} \overline{E_j}\right]\right]$$
(note that $\neq $ sign). The remaining algebra is unchanged, but this lower bound only accounts for contributions to $\E_\calD[(V_t-\tau)^+]$ for realizations where a single $V_i\geq \tau$ event occurs, in which case the algorithm achieves this excess, regardless of arrival order.
\end{proof}

\section{Deferred Proofs of \Cref{sec:assuming-independence}}\label{app:poi-independence}

In this section we prove the deferred parts of \Cref{thm:corr-blind-gap-many-algos}. 
This includes the slight extension of the lemma of \cite{caragiannis2021relaxing}, and proofs that the optimal online policy (assuming independence) and the single threshold algorithm accepting the first value $V_i\geq \frac{1}{2}\E_{\bot}[\max_i V_i]$ both achieve a competitive ratio of $\frac{1}{4}\left(1-\frac{1}{e}\right)$.

\poimanyalgs*
First, we recall the construction and prove its claimed pairwise-independence and marginals.

\paragraph{The construction.} Fix $n\geq 2$ and $r<1$ with $rn\geq1$. Consider $n+1$ items, with $V_i\sim \Ber(1/n)$ for $i=1,\dots,n$ and $V_{n+1}\sim rn\cdot \Ber(1/n)$.
    Define a joint distribution $\calD$ as follows: with probability $\frac{n+1}{2n}$, choose two items uniformly at random and make them nonzero (items $1,\dots,n$ take value $1$, item $n+1$ takes value $rn$), and with probability $\frac{n-1}{2n}$ all items are zero. This distribution has the stated marginals and is pairwise independent, since $T=\sum_i X_i$ for $X_i = \mathds{1}[V_i\neq 0]$ satisfies $\E[T]=2\frac{n+1}{2n} = \frac{n+1}{n}$ and $\E[{T\choose 2}/{n+1 \choose 2}]=\frac{n+1}{2n}/{n+1 \choose 2} = \frac{1}{n^2}$, which we recall is sufficient for pairwise independence by  \Cref{lem:unfirom-T-subsets} and \Cref{fact:closure-props} (as $V_i = c_i\cdot X_i$ for some real $c_1,\dots,c_{n+1}$).

  \begin{obs}[Optimal algorithm] \label{obs:opton13}
      The optimal (correlation aware) algorithm achieves value $\mathbb{E}[\mathrm{OPT}_\calD]=r+\frac{n-1}{2n}$ on this family of instances. Thus, $\lim_{n\to \infty,r\to 1^-} \mathbb{E}[\mathrm{OPT}_\calD] = \frac{3}{2}$.
  \end{obs}
  \begin{proof}
    An online algorithm can simply wait to accept the second nonzero item whenever $\vec{V}\neq \vec{0}$. 
    Since the last nonzero is always $\max_i V_i$, and since there are either zero or two nonzero items in this distribution, where $\Pr[V_{n+1}\neq 0]=\frac{1}{n}$ and 
    $\Pr[(\vec{V}\neq \vec{0}) \wedge (V_{n+1}=0)] = \frac{n+1}{2n} - \frac{1}{n} = \frac{n-1}{2n}$, this algorithm achieves value 
    \begin{align*}
    \mathbb{E}[\mathrm{OPT}_\calD]
    & = \E_\calD[\max_i V_i] =
    rn\cdot \frac{1}{n} + \frac{n-1}{2n}
    =
    r+\frac{n-1}{2n}. \qedhere 
    \end{align*}
\end{proof}
    We show that many algorithms assuming independence (and the same marginals) achieve value at most $\frac{1}{2}$ when applied to this pairwise-independent instance, due to the same common pitfall.

    \begin{obs}[Early Acceptance]\label{obs:early13}
        Any algorithm $ALG$ that accepts the first nonzero value on this instance has expected value $\frac{n+1}{2n}$ on this family of instances. Thus, $\lim_{n\to \infty} \E_\calD[val(\calA,\vec{V})] = \frac{1}{2}$.
    \end{obs}
    \begin{proof}
        Since $\vec{V}\neq \vec{0}$ implies that more than one value is non-zero, the first nonzero (if any) must be in $V_1,\dots,V_n$ and thus have value one. Thus, 
    \begin{align*}
    \mathbb{E}_\calD[val(\calA,\vec{V})] & = \Pr_\calD[\vec{V}\neq \vec{0}]= \frac{n+1}{2n}.\qedhere 
    \end{align*}
    \end{proof}

Thus, to prove a PoI of $\frac{1}{3}$ for the above algorithms, we only need to prove that all these algorithms accept the first nonzero item.

\begin{proof}[Proof (of \Cref{thm:corr-blind-gap-many-algos})]
    By \cref{obs:opton13,obs:early13}, for $n\to\infty$ and $r\to 1^-$, any algorithm $ALG$ that accepts the first nonzero has PoI of 
    $$\lim_{n\to\infty, r\to 1^-}\frac{\E_\calD[val(\calA,\vec{V})]}{\E_\calD[OPT_\calD]} = \frac{1/2}{3/2} = \frac{1}{3}.$$
    We prove that (almost) all algorithms considered in this theorem accept the first nonzero.
    
    Consider the optimal online algorithm for the same marginals under full independence.
    This algorithm accepts the first value $V_i$ whose value exceeds the \emph{continuation value} $U_{i+1}$, i.e., the algorithm's gain if it rejects the first $i$ values.
    With this notation, $U_{n+1}=rn\cdot \frac{1}{n}=r$, and~for~all~$i\leq n$:
    \[
    U_i=\Bigl(1-\frac1n\Bigr)U_{i+1}+\frac1n\max\{1,U_{i+1}\}.
    \]
    Since $r<1$, we have by backward induction on $i$ that 
    \[
    U_i = \Bigl(1-\frac1n\Bigr)U_{i+1}+\frac1n < 1.
    \]
    Hence all thresholds are below $1$, so the policy accepts the first nonzero value it encounters.

    Next, consider the half-expectation threshold algorithm:
    For the product distribution:
    \[
    \frac{1}{2}\cdot \E_\bot[\max_i V_i]
    =
    \frac{1}{2}\cdot \left(r+\left(1-\frac1n\right)\left(1-\left(1-\frac1n\right)^n\right)\right) < \frac{1}{2}\cdot \left(r+\left(1-\frac1n\right)\right)
    <1,
    \]
    since $r<1$.
    So, since all nonzero values are at least one, the algorithm accepts the first nonzero.

    Next, consider the median threshold: For the product distribution and $n$ sufficiently large: 
    \[
    \Pr_\bot[\max_i V_i=1]=1-\left(1-\frac1n\right)^{n+1}-\frac{1}{n} > \frac12.
    \]
    The median-threshold algorithm therefore accepts the first item with value at least $median_\bot(\max_i V_i)=1$, which is again the first nonzero item under $\calD$.

Finally, consider the single-sample algorithm, which accepts the first value $V_i\geq \max_i \tilde{V}_i$, for $\tilde{\vec{V}}$ drawn independently from the same (joint) distribution as $\vec{V}$.
Since $\Pr[\max_i \tilde{V}_i\leq 1]=\Pr[\tilde{V}_{n+1} = 0]=1-\frac{1}{n}$, the algorithm accepts the first nonzero value (which has value exactly one), or even accepts the first value even if zero (if $\max_i \tilde{V}_i = 0$), with probability $1-\frac{1}{n}$, contributing at most $\big(1-\frac{1}{n}\big)\cdot \frac{n+1}{2n}$ to its expected gain. Conversely, if $\max_i \tilde{V}_i=rn$, then the algorithm achieves an expected gain of $rn\cdot \Pr[\max_i V_i = rn] = rn\cdot \frac{1}{n} = r$.
So, this algorithm's gain is $\E_{\calD, \tilde{V}}[val(\calA,\vec{V})]\leq \big(1-\frac{1}{n}\big)\cdot \frac{n+1}{2n} + \frac{1}{n}\cdot r$, and this upper bound, too tends to $\frac{1}{2}$ as $n\to \infty$, and implies the same PoI upper bound of $\frac{1}{3}$ holds for this algorithm, too.
\end{proof}

Next, we turn to the algorithms whose analyses were deferred from \Cref{sec:assuming-independence}.
\independencenotcostly*
Recall that the median rule was analyzed above, and the sample-based algorithm is due to \cite{gupta2025pairwise}. It remains to analyze the first two algorithms.

Let $\tau_i$ be the threshold used by dynamic program at time $i$, and let $DP_i$ denote the expected value of the dynamic program starting from item $i$, and define
\[
p_i := \Pr[V_i\ge \tau_i],
\qquad
z_i := \E[(V_i-\tau_i)^+],
\qquad
Z_i := (V_i-\tau_i)^+,
\qquad
S:=\sum_{i=1}^n p_i.
\]

\begin{lem}\label{lem:dp-excess-decomposition} The expected value of the dynamic program under the product distribution is \begin{align*} \E_{\perp}[DP] =\sum_{i=1}^n z_i.
\end{align*} 
\end{lem} 

\begin{proof} For each $i$, let $DP_i$ denote the expected value of the dynamic program starting from item $i$. By the Bellman recursion, \[ DP_i = \E[\max\{V_i,\tau_i\}] = DP_{i+1}+z_i, \] which by iteration on $i$ and using $DP_{n+1}=0$ yields \begin{align*} \E_{\perp}[DP] & = DP_1 = DP_2 + z_1 = DP_3 + z_2 + z_1 = \dots = DP_{n+1} + \sum_{i=1}^n z_i = \sum_{i=1}^n z_i.
\qedhere \end{align*}
\end{proof}

\begin{cor}\label{cor:dp-threshold}
For every $i$,
\[
\tau_i = DP_{i+1} = \sum_{j>i} z_j.
\]
\end{cor}
\begin{proof}
The equality \(\tau_i=DP_{i+1}\) follows from the Bellman recursion defining the
threshold at time \(i\). Applying Lemma~\ref{lem:dp-excess-decomposition} to the
suffix instance consisting of items \(i+1,\ldots,n\) gives the required.
\end{proof}

\begin{thm}
    Under pairwise independence, the competitive ratio is at least $\frac{1}{4}\left(1-\frac{1}{e}\right)\approx 0.158$ for the optimal online policy for the independent setting.
\end{thm}

\begin{proof}

Let $E_i:=\{V_i\ge \tau_i\}$ and write
\[
\E_{\calD}[DP]=APX_1^\calD+APX_2^\calD,
\]
where the two terms are the contribution of the threshold and of the excess, respectively:
\begin{align*}
APX_1^\calD
& :=
\sum_i \tau_i\cdot \Pr_{\calD}[i\text{ is reached and }E_i], \
& APX_2^\calD
& :=
\sum_i \E_{\calD}[Z_i\cdot \mathds{1}[i\text{ is reached}]].
\end{align*}
For every $i$,
\[
{\{i\text{ is not reached}\}}\subseteq \bigcup_{j<i}E_j.
\]
Therefore, using the union bound and pairwise independence, we have
\begin{align*}
\E_{\calD}[Z_i\cdot \mathds{1}[i\text{ is reached}]]
&\ge
\E_{\calD}\left[Z_i\cdot \left(1-\mathds{1}\left[\bigvee_{j<i}E_j\right]\right)\right] \\
& \ge
\E_{\calD}\left[Z_i\cdot \left(1-\sum_{j<i}\mathds{1}[E_j]\right)\right] \\
& =
z_i\left(1-\sum_{j<i}p_j\right).
\end{align*}
Similarly,
\begin{align*}
\Pr_{\calD}[i\text{ is reached and }E_i]
&=
\Pr_{\calD}\left[E_i\wedge \overline{\bigvee_{j<i}E_j}\right] \\
& \ge
\Pr_{\calD}\left[E_i\cdot \left(1-\sum_{j<i}\mathds{1}[E_j]\right)\right] \\
& =
p_i\left(1-\sum_{j<i}p_j\right).
\end{align*}
Let $S_i:=\sum_{j<i}p_j,$
and let $k$ be the last index satisfying $S_k\le 1$. Then $S_i\le 1$ for all $i\le k$. Hence, by the previous two bounds,
\begin{align*}
\E_{\calD}[DP]
&=
APX_1^\calD+APX_2^\calD \
\ge
\sum_{i\le k}(z_i+\tau_i p_i)(1-S_i).
\end{align*}
Using Corollary~\ref{cor:dp-threshold}, namely $\tau_i=\sum_{r>i}z_r$, the right-hand side can be rewritten as
\begin{align*}
\sum_{i\le k}
(z_i+\tau_i p_i)(1-S_i)
&=
\sum_{i\le k}
z_i\left(1-S_i+\sum_{r<i}p_r(1-S_r)\right) \
+
\sum_{i>k}
z_i\sum_{r\le k}p_r(1-S_r).
\end{align*}
We now lower bound the coefficient of each $z_i$. First, for $i\le k$, since $S_i\le 1$,
\begin{align*}
\sum_{r<i}p_r(1-S_r)
&=
\sum_{r<i}(S_{r+1}-S_r)(1-S_r) \
\ge
\int_0^{S_i}(1-x)dx \
=
S_i-\frac{S_i^2}{2}.
\end{align*}
Therefore,
\begin{align*}
1-S_i+\sum_{r<i}p_r(1-S_r)
&\ge
1-S_i+S_i-\frac{S_i^2}{2} \
=
1-\frac{S_i^2}{2} \
\ge
\frac12.
\end{align*}
Next, for $i>k$, by the definition of $k$ we have
\[
S_k\le 1<S_{k+1}.
\]
Thus,
\begin{align*}
\sum_{r\le k}p_r(1-S_r)
&=
\sum_{r\le k}(S_{r+1}-S_r)(1-S_r) \
\ge
\int_0^1(1-x)dx \
=
\frac12.
\end{align*}
Hence every coefficient of every $z_i$ is at least $\frac12$. Consequently,
\begin{align}
\E_{\calD}[DP] 
&\ge
\frac12\sum_{i=1}^n z_i \
=
\frac12\E_{\perp}[DP],\label{eqn:GWFOCS24-like}
\end{align}
where the equality follows from Lemma~\ref{lem:dp-excess-decomposition}.
Finally, by the classical guarantee for the dynamic program under independence, and by the correlation gap for monotone submodular functions \cite{calinescu2011maximizing}
(see also \cite[Lemma~3.8]{vondrak2007submodularity}), applied to
$f(S)=\max_{i\in S}V_i$, we obtain
\begin{align*}
\E_\calD[DP]
&\ge
\frac12\E_\perp[DP] 
\ge
\frac14\E_\perp\left[\max_i V_i\right] 
\ge
\frac14\left(1-\frac1e\right)
\E_\calD\left[\max_i V_i\right]. \qedhere 
\end{align*}

\end{proof}
\begin{rem}\label{rem:forGWFOCS24}
    Note that \Cref{eqn:GWFOCS24-like} implies that under pairwise independence the gain of the optimal algorithm is at least $\frac{1}{2}$ of its gain under independence. This should be contrasted with auction design settings, where \cite{gravin2024robustness}  showed that Myerson's auction, optimal under mutual independence, can lose an $\Omega(n)$ factor in revenue under pairwise independence. 
\end{rem}

The same bound can be achieved by the even simpler single-threshold algorithm using half of the prophet's value as a threshold.

\begin{thm}
    Under pairwise independence, the competitive ratio is at least $\frac{1}{4}\left(1-\frac{1}{e}\right)\approx 0.158$ for the single-threshold algorithm accepting the first value $V_i\geq \frac{1}{2}\E_\bot[\max_iV_i]$.
\end{thm}
\begin{proof}
Let $APX$ denote the expected reward of the algorithm under $\calD$. Following
the decomposition used in Caragiannis et al., we write
\[
APX=APX_1+APX_2,\qquad
APX_1=\tau\cdot\Pr_{\calD}\!\left[\max_iV_i\ge\tau\right],\qquad
APX_2=\E_{\calD}\!\left[(V_t-\tau)^+\right].
\]
where $t$ is the index accepted by the algorithm.
 Let
\[
S := \sum_{i=1}^n \Pr[V_i \ge \tau].
\]

By \cite{caragiannis2021relaxing} (see \Cref{lem:pi-threshold-surplus} for the second inequality),
\begin{align*}
APX_1 & \ge \frac{S}{1+S}\,\tau,\\
APX_2 & \ge (1-S)\sum_{i=1}^n \E[(V_i-\tau)^+],
\end{align*}
while by standard analyses of single-threshold algorithms under full independence (e.g., \cite{kleinberg2012matroid})
$$\E_\bot[\max_i V_i] 
\le
\tau+\sum_{i=1}^n \E[(V_i-\tau)^+].$$

Taking $\tau=\frac{1}{2}\E_{\perp}[\max_i V_i]$ yields
\[
\sum_{i=1}^n \E[(V_i-\tau)^+] \ge \frac{1}{2}\E_\perp[\max_i V_i].
\]

If $S\ge 1$, then
\[
APX \ge APX_1 \ge \frac{1}{2}\tau = \frac{1}{4}\E_\perp[\max_i V_i].
\]
Otherwise,
\[
APX
\ge
\left(\frac{S}{1+S}+1-S\right)\frac{1}{2}\E_\perp[\max_i V_i]
\ge
\frac{1}{4}\E_\perp[\max_i V_i],
\]
where the minimum is attained at $S=1$.

Finally, by the correlation gap for $\max$,
\[
\E_\perp[\max_i V_i] \ge (1-1/e)\E_\calD[\max_i V_i],
\]
and hence
\begin{align*}
APX & \ge \frac{1}{4}\left(1-\frac1e\right)\E_\calD[\max_i V_i] \ge 0.158\,\E_\calD[\max_i V_i].
\qedhere
\end{align*}
\end{proof}

\bibliographystyle{alpha}
\bibliography{abb,ultimate}

\end{document}